\documentclass[10pt,journal,compsoc]{IEEEtran}
\usepackage{ifpdf, flushend,subfigure}
\DeclareUnicodeCharacter{3000}{ }

\ifCLASSINFOpdf
  \usepackage[pdftex]{graphicx}
  \graphicspath{{../pdf/}{../jpeg/}}
  \DeclareGraphicsExtensions{.pdf,.jpeg,.png}
\else
  \usepackage[dvips]{graphicx}
  \graphicspath{{../eps/}}
  \DeclareGraphicsExtensions{}
\fi
\usepackage[cmex10]{amsmath}  
\usepackage{mathtools}        
\usepackage{amssymb}
\usepackage{amsfonts}
\usepackage{bm}               
\usepackage{amsthm}  

\usepackage{epstopdf}

\usepackage{graphicx}
\graphicspath{{./}{../}}
\usepackage{pdflscape}

\usepackage{array}
\usepackage{multirow}
\usepackage{float}
\usepackage{eqparbox}
\usepackage{mdwmath}
\usepackage{mdwtab}
\usepackage{caption}
\usepackage{subcaption}      

\usepackage{algorithm}
\usepackage{algpseudocode}  
\usepackage{textcomp}
\usepackage{csquotes}
\usepackage{enumitem}
\usepackage{ifthen}
\usepackage{nomencl}
\usepackage{xfrac}            
\usepackage{nicefrac}         

\usepackage{tikz}
\usepackage{tikz-3dplot}
\usetikzlibrary{positioning,arrows,calc,math,angles,quotes,decorations.text}
\usepackage{blochsphere}

\usepackage{physics} 
\usepackage{braket}
\usepackage{stackengine}
\stackMath

\usepackage{cite}
\usepackage{hyperref}         
\usepackage{xcolor}
\usepackage{upgreek}

\newcommand{\argmin}{\operatornamewithlimits{argmin}}

\newcommand{\beq}{\begin{equation}}
\newcommand{\eeq}{\end{equation}}
\newcommand{\beqn}{\begin{eqnarray}}
\newcommand{\eeqn}{\end{eqnarray}}
\newcommand{\beqno}{\begin{eqnarray*}}
\newcommand{\eeqno}{\end{eqnarray*}}
\newcommand{\bma}{\begin{displaymath}}
\newcommand{\ema}{\end{displaymath}}
\newcommand{\bnu}{\begin{enumerate}}
\newcommand{\enu}{\end{enumerate}}
\newcommand{\bce}{\begin{center}}
\newcommand{\ece}{\end{center}}
\newcommand{\btb}{\begin{tabular}}
\newcommand{\etb}{\end{tabular}}

\newtheorem{theorem}{Theorem}[section]

\newtheorem{proposition}[theorem]{Proposition}
\newtheorem{corollary}[theorem]{Corollary}

\newtheorem{remark}[theorem]{Remark}

\usepackage{amsmath,amssymb,amsfonts,mathtools,bm}
\usepackage{booktabs,multirow,array}
\usepackage{graphicx}
\usepackage{cite}
\usepackage{url}
\usepackage{xcolor}

\usepackage{tikz}
\usetikzlibrary{arrows.meta,positioning,fit,calc,shapes.geometric}
\usepackage{microtype}

\newcommand{\R}{\mathbb{R}}
\newcommand{\E}{\mathbb{E}}

\newcommand{\clip}{\operatorname{clip}}

\newcommand{\softmax}{\operatorname{softmax}}

\newcommand{\Id}{\mathbf{1}}

\usepackage{subcaption} 

\begin{document}

\title{Communication-Aware Hybrid Quantum--Classical Multi-Agent RL for Self-Adaptive Multi-Source Tracking}

\author{Duong The~Do~\IEEEmembership{Student Member,~IEEE,}
        and~Duong Tung~Nguyen,~\IEEEmembership{Member,~IEEE}
\thanks{D.T. Do and D.T. Nguyen are with the School of ECEE, Arizona State University, Tempe, AZ, 85281 USA e-mail: \{duongdo, duongnt\}@asu.edu. (\textit{Corresponding author}: D.T. Do).}
}

\IEEEtitleabstractindextext{

\begin{abstract} 
    Self-adaptive sensor networks must autonomously coordinate sensing and communication under partial observability, finite energy, unreliable links, sensor failures, and corrupted measurements. We formulate multi-source tracking as a constrained cooperative decentralized partially observable Markov decision process and propose \emph{HQ-MAPPO}, a communication-aware hybrid quantum--classical multi-agent reinforcement learning framework for distributed sensor intelligence. Each sensor acts as an autonomous agent with factored sensing and transmission decisions, while centralized training uses a permutation-invariant set critic. Communication is modeled operationally: only successfully delivered measurements contribute to the distributed tracker, and per-agent token budgets guarantee pathwise communication feasibility. The actor incorporates a six-qubit variational feature map with ring-structured $R_{ZZ}$ interactions. To distinguish interaction effects from generic nonlinear representation effects, we construct an exact classical Bloch-vector surrogate of the separable circuit and a structured trigonometric control. Policies trained with 12 sensors are evaluated without retraining on up to 24 sensors under nominal, in-distribution, and severe out-of-distribution stress. At 24 sensors, the $R_{ZZ}$ actor achieves $23.22\pm4.68$ return and $0.284\pm0.013$ tracking RMSE under nominal operation, compared with $13.49\pm5.77$ and $0.296\pm0.016$ for the exact separable surrogate. Under in-distribution stress, the corresponding returns are $-21.39\pm3.03$ and $-30.76\pm9.81$. The RZZ-versus-separable improvement is consistent across all three independent training seeds in nominal and in-distribution conditions, whereas severe distribution shift favors hand-designed heuristics. These results support the usefulness of a trainable nonseparable interaction representation relative to the exact separable control for resource-constrained multi-agent sensing and communication, while retaining size-compatible decentralized execution.
\end{abstract}


}
\maketitle

\section{Introduction}
\label{sec:introduction}
    \IEEEPARstart{D}{istributed} sensor networks are increasingly expected to operate as \emph{autonomous decision systems} rather than passive data-acquisition infrastructures, with sensing nodes actively managing measurement acquisition, sensor scheduling, information fusion, and limited network resources \cite{ng2000sensormanagement, xiong2002multisensor, feng2026goal}. In self-adaptive cyber-physical environments, modern sensing nodes may need to determine not only \emph{whether} to acquire a measurement, but also \emph{at what fidelity} to sense, whether the acquired information is sufficiently valuable to communicate, and how aggressively to expend finite energy and communication resources \cite{he2006scheduling, ling2011localized, fu2012allocation}. These decisions become tightly coupled when multiple dynamic phenomena must be tracked under sensor failures, corrupted measurements, packet loss, stale information, and changing resource availability. Related work on active sensing, decentralized search, and multi-target tracking has similarly emphasized the interaction among information acquisition, estimation, and distributed decision making \cite{jeong2020, yehoshua2021, kim2023, banerjee2024}. A high-fidelity local measurement provides little system-level value if it is never communicated, whereas indiscriminate sensing and transmission can rapidly exhaust resources required for future tracking. Learning when information is worth acquiring and sharing is therefore central to self-adaptive distributed sensor intelligence.

    Multi-agent reinforcement learning (MARL) provides a natural framework for this sequential coordination problem since distributed sensors can be modeled as cooperative agents acting under partial observability \cite{sutton2018, lowe2017, rashid2018, foerster2018}. Centralized training with decentralized execution (CTDE) further permits network-level information to improve learning while retaining local policies at deployment \cite{bernstein2002, lowe2017, foerster2018, yu2022mappo}. This paradigm is well suited to sensor networks, where an offline simulator or digital twin can provide network-wide training information and team-level supervision, whereas deployed nodes must act using only locally available information and successfully received messages. But, three challenges remain.

    \emph{First}, communication must be part of the physical information process, not merely an auxiliary reward penalty. Learned communication has been widely studied in MARL \cite{sukhbaatar2016, foerster2016comm}, but in a physical sensor network information becomes useful only after it is acquired, selected for transmission, permitted by the available resources, successfully delivered over the communication graph, and retained with finite message age. A communication-aware sensing formulation must therefore couple acquisition, transmission requests, execution feasibility, delivery, freshness, and downstream estimation. 
    
    \emph{Second}, adaptation must remain feasible under finite resources. Constrained Markov decision processes (MDP) provide a principled framework for resource-aware sequential decisions \cite{altman1999}, but different sensing resources require different notions of feasibility. Average energy consumption may be controlled as a long-horizon expected constraint, whereas a finite transmission inventory should be respected on every realized trajectory. This motivates combining constrained policy optimization with structural communication-budget enforcement. 
    
    \emph{Third}, the decentralized policy must represent interactions among measurement quality, uncertainty, message freshness, sensor health, residual energy, communication opportunity, and tracking context. Variational quantum circuits (VQCs) provide one structured family of compact nonlinear representations \cite{benedetti2019, cerezo2021, schuld2021} and have been explored in reinforcement learning \cite{chen2020, lockwood2020} and multi-agent settings \cite{yun2022, yun2023}. However, improved performance of a hybrid quantum--classical policy does not imply a uniquely quantum mechanism; similar gains may arise from periodic nonlinearities or classical pairwise interactions. Appropriate mechanism controls are hence essential.

    To address these challenges, we propose \emph{HQ-MAPPO}, a communication-aware hybrid quantum--classical extension of multi-agent proximal policy optimization \cite{schulman2017ppo, yu2022mappo} for self-adaptive multi-source tracking. We formulate the sensor network as a constrained cooperative decentralized partially observable Markov decision process (Dec-POMDP) in which each sensor selects factored sensing and communication actions. A measurement becomes eligible for network-level tracking only after a feasible transmission is executed and successfully delivered through the modeled communication process. Per-agent communication tokens impose a pathwise transmission limit, while average energy expenditure is incorporated through constrained policy learning.

    HQ-MAPPO follows CTDE with a parameter-shared decentralized actor and a permutation-invariant centralized critic. Each actor uses a fixed-dimensional 18-feature information representation constructed from local sensing, resource state, successfully received-message statistics, information age, uncertainty, remaining communication tokens, and tracker feedback, while excluding true source positions, clean measurements, and physical tracking error. The critic uses shared embeddings and symmetric mean/max pooling \cite{zaheer2017}, making it invariant to sensor ordering. Together with parameter sharing and fixed-dimensional actor inputs, this architecture is \emph{size compatible}: the same learned actor can be evaluated at different sensor counts without changing its architecture or parameter dimension.

    The hybrid actor augments the local observation with a six-qubit variational feature map containing trainable local rotations and ring-structured $R_{ZZ}$ interactions. The resulting six $Z$ and six $ZZ$ expectation values are concatenated with the original observation before separate sensing and communication heads. To isolate the role of this representation, we construct an exact analytic classical Bloch-vector surrogate of the no-entanglement circuit and a structured trigonometric control. The exact surrogate reproduces the complete noiseless separable feature map without statevector simulation, allowing performance differences associated with the trainable interaction structure to be distinguished from those arising from the separable quantum representation.

    Our circuit analysis further shows that nonterminal $R_{ZZ}$ gates can generate measurable cross-coordinate coupling terms, whereas the terminal $R_Z$--$R_{ZZ}$ block commutes with the adopted $Z/ZZ$ readout and is exactly redundant. Consequently, the depth-two six-qubit circuit contains six, rather than twelve, functionally active trainable $R_{ZZ}$ interactions. This observable-based analysis identifies the effective interaction budget and clarifies the appropriate mechanism comparison: the present experiments test the learned nonseparable $R_{ZZ}$ representation against exact separable and structured nonlinear controls, whereas a uniquely quantum interpretation requires an equally structured classical pairwise-interaction control.
    
    Our main contributions are summarized as follows. 
    \begin{itemize}[leftmargin=*] 
        \item \textbf{Communication-aware constrained sensing formulation.} 
            We formulate multi-source tracking as a cooperative constrained Dec-POMDP with explicit sensing-fidelity and communication decisions. Requested, executed, and successfully delivered transmissions are distinguished; communication tokens provide a pathwise transmission guarantee, while energy is incorporated through constrained policy learning. 
        \item \textbf{Size-compatible CTDE for self-adaptive sensor intelligence.}
            HQ-MAPPO combines a parameter-shared decentralized actor, a fixed-dimensional execution-time information representation, and a permutation-invariant centralized set critic, enabling direct evaluation with $N=24$ sensors after training only with $N=12$, without modifying the actor architecture or parameters. 
        \item \textbf{Controlled hybrid representation and mechanism analysis.} 
            We integrate a six-qubit $R_{ZZ}$ feature map into the decentralized actor, construct an exact classical surrogate of its separable counterpart together with a structured trigonometric control, and analytically identify the six functionally active trainable pair couplings through observable-based circuit pruning. 
        \item \textbf{Multi-regime systems evaluation.} 
            We jointly evaluate tracking accuracy, coverage, energy, communication, behavior-cloning improvement, hard-budget feasibility, and perceived-versus-true tracking quality under nominal, in-distribution, severe OOD, and zero-shot team-size transfer conditions. Evaluation is performed across independently trained policies, with the training seed treated as the statistical unit. 
    \end{itemize}
    All learned policies are trained with $N=12$ sensors and $K=3$ moving sources and evaluated both at $N=12$ and, without retraining, at $N=24$. Under nominal and in-distribution conditions, the direction of the HQ-RZZ improvement over the exact separable surrogate in both return and tracking RMSE is consistent across all three independent training seeds at both tested network sizes. In the zero-shot $N=24$ nominal setting, HQ-RZZ additionally achieves a favorable joint tracking--resource tradeoff relative to the evaluated learned and heuristic policies.

    Severe OOD stress produces a different conclusion: hand-designed heuristics outperform the learned policies when multiple disturbance dimensions move beyond the training support, exposing an important robustness boundary of reactive adaptation with frozen policy parameters. Accordingly, the current evidence supports a communication-aware self-adaptive sensing architecture and a useful trainable nonseparable interaction representation relative to the exact separable control.

\section{Related Work}
\label{sec:related_work}

\textbf{CTDE, MARL, and Goal-Oriented Communication.}
    Decentralized partially observable control is fundamentally challenging because each agent acts from information that is incomplete with respect to the global system state. Classical complexity results for decentralized MDP establish the difficulty of exact planning in such settings \cite{bernstein2002}. Modern MARL therefore relies on approximation, parameter sharing, centralized training, and structural assumptions to obtain tractable cooperative policies. Approaches include value decomposition \cite{sunehag2018}, QMIX \cite{rashid2018}, counterfactual policy gradients \cite{foerster2018}, and multi-agent actor--critic methods \cite{lowe2017}.

    Proximal policy optimization (PPO) provides the clipped on-policy update used in this work \cite{schulman2017ppo}, while MAPPO demonstrates that a carefully implemented PPO-based CTDE framework can provide a strong cooperative MARL baseline \cite{yu2022mappo}. Generalized advantage estimation (GAE) supplies the temporal credit estimator used during optimization \cite{schulman2016gae}. A separate architectural question concerns how a centralized value function should represent a variable team. Critics based on fixed concatenation can depend on agent ordering and input cardinality, whereas set- and graph-structured models provide more flexible alternatives. Deep Sets gives a general permutation-invariant set-function construction \cite{zaheer2017}, and graph-attention actor--critic methods explicitly learn relational structure among agents \cite{ryu2020hama}. Recent distributed graph-attention approaches further investigate replacing centralized information with peer-to-peer relational inference; DG-MAPPO is one recent example in this direction \cite{shaik2026dgmappo}.

    Communication itself can also be learned as part of cooperative decision making. CommNet \cite{sukhbaatar2016} and differentiable inter-agent learning \cite{foerster2016comm} demonstrated that task-dependent communication protocols can emerge through joint optimization. Graph-structured MARL later introduced learned relational aggregation and attention for selecting or weighting information from other agents \cite{ryu2020hama}. These approaches typically study communication as a learned representation or message-passing mechanism.

    In cyber-physical systems, however, communication also constitutes a physical resource whose value depends on the downstream task. \cite{mason2024cppomdp} formulate joint communication and control through a Cyber-Physical POMDP, illustrating the broader goal-oriented communication principle that information exchange should be optimized according to its control value. Communication-efficient decentralized MARL has likewise considered explicit restrictions on information exchange; for example, \cite{chen2024commdec} studies quantized communication for cooperative adaptive cruise control.

    HQ-MAPPO builds on these directions but adopts a different communication semantics. The deployed actor does not receive unrestricted neural messages, a global graph embedding, or other agents' raw observations. Instead, neighbor-dependent information enters the actor only through receiver-side records generated by the modeled physical communication process. Transmission is an explicit decision; requested, executed, and successfully delivered communication are distinguished; stale information remains available with finite age; and a finite token inventory imposes a hard per-agent execution limit. The centralized critic processes the network-wide set of decentralized agent observations during training and is discarded at deployment. Therefore, centralization improves value estimation without replacing the physical communication process used by the decentralized actors.

\vspace{0.2cm}
\noindent \textbf{Active Sensing, Search, and Multi-Source Tracking.}
    Target search and tracking have motivated active sensing because sensing location, fidelity, timing, and information exchange directly affect estimation quality. Learning-based approaches increasingly replace explicit long-horizon information planners with policies learned through interaction. \cite{jeong2020} studies active tracking of dynamic targets under partial knowledge, while \cite{yehoshua2021} develops decentralized reinforcement learning for multi-target search by teams of aerial agents. \cite{kim2023} combines distributed Gaussian-process belief construction with MARL for target search and tracking. \cite{banerjee2024} considers decentralized active search and tracking when targets may outnumber agents, including asynchronous communication and unreliable information exchange.

    These studies establish the importance of distributed learning and belief formation for active search and tracking, but \emph{our problem emphasizes a different control interface and resource model}. Our agents are stationary distributed sensing nodes rather than mobile search platforms. Each node separately chooses sensing fidelity and whether to request transmission, creating a temporal distinction between acquiring information and making it network available. Communication is subject to graph connectivity, packet loss, message aging, and a hard per-node transmission inventory, while the stress model jointly includes sensing noise, partial sensor failure, spoofing, packet loss, and edge dropout.

    The downstream estimator is intentionally lightweight. Rather than coupling the policy to a high-capacity learned centralized tracker, we use a communication-conditioned network-level tracking module so that differences among policies primarily reflect the quality, freshness, and spatial diversity of the information they choose to acquire and communicate. The resulting experimental question is therefore not only whether multiple sources can be tracked, but whether a decentralized policy can allocate sensing and communication resources effectively while doing so.

\vspace{0.2cm}
\noindent \textbf{Variational Quantum Models and QRL.}
    Variational quantum algorithms combine parameterized quantum circuits with classical optimization and constitute a major model family for near-term quantum computing \cite{preskill2018, cerezo2021}. In quantum machine learning, both data encoding and the chosen observable set influence the accessible function class \cite{schuld2021}, while parameterized quantum circuits have been studied as nonlinear learning models \cite{benedetti2019, abbas2021}. Their practical use is nevertheless affected by optimization difficulties such as barren plateaus and noise-induced gradient suppression, motivating shallow structured ans\"atze and careful empirical validation \cite{mcclean2018,wang2021}.

    Quantum reinforcement learning (QRL) has explored variational circuits as policy and value-function approximators. \cite{chen2020} study variational quantum circuits for deep reinforcement learning, while Lockwood and Si \cite{lockwood2020} investigate reinforcement learning with variational quantum policies. \cite{yun2022} extend this direction to quantum multi-agent reinforcement learning through variational circuit design and subsequently to multi-agent meta-reinforcement learning \cite{yun2023}. These studies demonstrate that variational quantum representations can be embedded within sequential and multi-agent learning pipelines.

    At the same time, benchmarking work has emphasized that conclusions in QRL are highly sensitive to model capacity, baseline construction, stochastic training variability, and statistical methodology \cite{meyer2025qrlbenchmark}. These concerns are particularly important for hybrid actors because replacing a classical layer with a variational circuit may simultaneously change periodic feature structure, interaction capacity, parameterization, and optimization geometry. A direct VQC-versus-MLP comparison therefore does not isolate the mechanism responsible for a performance difference.

    Our mechanism controls are designed around this issue. First, the no-entanglement circuit remains separable and its complete noiseless $Z/ZZ$ feature map admits an exact classical Bloch-vector realization. This provides a functionally exact classical surrogate of the separable representation rather than merely a similarly sized neural baseline. Second, a structured trigonometric model tests whether periodic nonlinear feature warping already explains the observed policy behavior. Third, for the entangling model, we analyze the measured observable directly and show that nonterminal $R_{ZZ}$ gates can introduce trainable nonseparable cross-coordinate couplings, whereas the terminal diagonal block is unobservable under the adopted readout.

    This distinction is important because the separable controls are not devoid of pairwise features: their $ZZ$ outputs reduce to factorized products of single-coordinate expectations. The comparison of interest is therefore between \emph{factorized pair-product structure} and a representation containing \emph{trainable nonseparable pair coupling}. Even this comparison does not establish that the useful interaction structure is uniquely quantum. An explicit classical model matched to the active pairwise topology and effective interaction-parameter budget remains the stronger control required for that interpretation.

\vspace{0.2cm}
\noindent \textbf{Positioning of Our Work.}
    The closest prior directions can therefore be organized into three complementary lines of research: \emph{(i)} CTDE, set-structured, and graph-structured MARL methods for cooperative decision making; \emph{(ii)} active sensing and goal-oriented communication methods that couple information acquisition or exchange to a downstream physical task; and \emph{(iii)} variational quantum reinforcement-learning methods that introduce parameterized quantum representations into policy or value approximation.

    HQ-MAPPO connects these directions in a resource-constrained distributed sensing setting. Accordingly, its novelty is not simply the use of MAPPO, Deep Sets, or a variational quantum circuit. Rather, the framework couples sensing fidelity, transmission requests, execution feasibility, packet delivery, message aging, tracking, and resource consumption within one cooperative decision process; combines this model with a size-compatible decentralized actor and permutation-invariant CTDE critic; and evaluates the hybrid representation via controls that reproduce the separable quantum feature map exactly.


\section{System and Constrained Dec-POMDP}
\label{sec:system}
    We consider a distributed sensing system in which stationary sensor nodes cooperatively track multiple moving physical sources while jointly deciding \emph{how accurately to sense} and \emph{whether to communicate}. The model distinguishes three information levels. The \emph{physical state} contains the source dynamics and true sensor condition and is hidden from deployed policies. The \emph{local information state} contains measurements and resource variables available at an individual sensor and may be noisy, failed, spoofed, or stale. Finally, \emph{network-available information} contains only sensor measurements that have successfully traversed the modeled communication graph. This separation prevents communication from being treated merely as an auxiliary cost: information becomes useful to the network-level tracking task only after physical acquisition and successful delivery.

\subsection{Sensor Network and Dynamic Multi-Source Field}
\label{subsec:network_sources}
    Let $\mathcal{I} = \{1,\ldots,N\}$ denote the set of stationary sensing agents. Sensor $i$ is located at $p_i \in \mathcal{D} \subset \R^2$, where $\mathcal{D}$ is a bounded two-dimensional sensing domain. Communication is described by an undirected graph $\mathcal{G}=(\mathcal{I},\mathcal{E})$ and sensor $i$ may exchange information only with nodes in its neighborhood $\mathcal{N}_i = \left\{j\in\mathcal{I}:(i,j)\in\mathcal{E} \right\}$.
    The formulation does not require a particular graph construction. 
    The environment contains $K$ moving physical sources. Source $k$ has position $z_{k,t}\in\mathcal{D}$ and velocity $v_{k,t}\in\R^2$. Away from the domain boundary, its nominal motion obeys 
    \begin{align}
    \label{eq:source_motion} 
        z_{k,t+1} = z_{k,t} + v_{k,t}. 
    \end{align} 
    When a source reaches the boundary of $\mathcal{D}$, the corresponding velocity component is reflected. Source velocities are heterogeneous, and their magnitudes are rescaled under stress to alter tracking difficulty without changing the underlying motion family.
    The clean contribution of source $k$ to sensor $i$ is modeled through a spatial radial kernel, 
    \begin{align}
    \label{eq:source_kernel} 
        g_{ik,t} = A_{k,t} \exp \left( - \frac{ \|p_i-z_{k,t}\|_2^2 }{ 2\sigma_s^2 } \right), 
    \end{align} 
    where $A_{k,t}$ controls source amplitude and $\sigma_s$ determines its spatial footprint. Thus, nearby sources produce stronger local activation, with influence decreasing smoothly with distance.
    
    To prevent the observation magnitude from increasing without bound when multiple sources influence the same sensor, we consider 
    \begin{align}
    \label{eq:clean_field}
        x_{i,t} = 1- \prod_{k=1}^{K} \left( 1-\bar g_{ik,t} \right), 
    \end{align} 
    where $\bar g_{ik,t} = \clip \left( g_{ik,t}, 0, 0.98 \right)$. Hence, $0\le x_{i,t}<1$. \eqref{eq:clean_field} is a \emph{bounded multi-source activation model}; it is not intended to describe coherent physical-wave superposition. A single strong source dominates the local response, while simultaneous source contributions increase activation without causing its scale to grow artificially with $K$.


\subsection{Cyber Stress and Actor-Visible Measurements}
\label{subsec:stress_measurements}
    The decentralized policy does not observe the clean field $x_{i,t}$. Each episode is instead associated with the stress configuration
    \begin{align}
    \label{eq:stress_vector} 
        \xi = \left( \sigma_\xi, p_{\mathrm{fail}}, p_{\mathrm{spoof}}, p_{\mathrm{loss}}, s_\xi, e_\xi, p_{\mathrm{edge}} \right), 
    \end{align} 
    which controls measurement noise, sensor-failure probability, spoofing probability, packet loss, source-speed scaling, initial energy, and communication-edge dropout. The parameters in $\xi$ remain fixed within an episode, whereas individual failure, spoofing, and communication events are realized stochastically over time conditional on $\xi$.

    Every node receives a low-power preview $y^{\mathrm{pre}}_{i,t} = \mathcal{C}_{\xi} \left( x_{i,t}; \sigma_{\mathrm{pre}} \right)$
    where $\mathcal{C}_{\xi}$ denotes the cyber-physical corruption operator. It first applies bounded measurement noise and then the active failure/spoofing process. Under a spoofing event, $y \leftarrow 1-y$
    whereas a failed sensor produces a bounded weakly informative reading. The actor additionally receives a noisy health diagnostic rather than a perfect binary failure indicator.

    The resulting information boundary is important. The decentralized actor never observes $x_{i,t}$, $z_{k,t}$, or the true sensor-failure state. These hidden quantities are used by the simulator for physical evolution, reward construction, and evaluation, but they are not provided to either the decentralized actor or the centralized critic used in this work. The critic instead processes the set of actor-visible information vectors defined in Section~\ref{sec:observation}. 
    
    Physical performance is always evaluated against the hidden source state. Consequently, corrupted or spoofed measurements can alter what the agents and tracker believe without redefining physical success. In particular, an attacker cannot improve the true tracking metric simply by generating a large false sensor reading.

\subsection{Factored Sensing and Communication Decisions}
\label{subsec:factored_actions}
    At each time step, sensor $i$ requests a factored action 
    \begin{align}
    \label{eq:factored_action} 
        a_{i,t}^{\mathrm{req}} = \big( u_{i,t}, c_{i,t}^{\mathrm{req}} \big), 
    \end{align} 
    where $u_{i,t} \!\in\! \mathcal{A}^S \!=\! \{ \mathrm{sleep}, \mathrm{low}, \mathrm{high} \}$ and $c_{i,t}^{\mathrm{req}} \!\in\! \mathcal{A}^C \!=\! \{0,1\}$.
    Sensing and communication are separated because they serve different control roles. A node may acquire a high-quality measurement and retain it locally, transmit a previously acquired measurement without sensing again, or remain inactive to preserve resources.

    For an active sensing action, the acquired measurement is generated using an action-dependent noise level, 
    \begin{align}
    \label{eq:active_measurement} 
        y^{\mathrm{sense}}_{i,t} = \mathcal{C}_{\xi} \left( x_{i,t}; \kappa(u_{i,t})\sigma_\xi \right), 
    \end{align} 
    where $\kappa_{\mathrm{low}} = 0.60, \kappa_{\mathrm{high}} = 0.28$. 
    
    High-fidelity sensing therefore produces a lower-noise observation but incurs a larger energy cost. If $u_{i,t}=\mathrm{sleep}$, the active measurement cache is not refreshed. A subsequent transmission can therefore communicate a previously acquired measurement, whose age is retained explicitly.

    The environment consequently couples two temporal resource decisions: acquiring fresher information consumes sensing energy, whereas increasing its network availability consumes communication resources.

\subsection{Physical Source Coverage}
\label{subsec:coverage}
    In addition to localization error, we measure whether the selected sensing actions physically cover the moving sources. The action-dependent sensing gains are $\eta_{\mathrm{low}} = 0.38, \eta_{\mathrm{high}} = 0.72$, with $\eta_{\mathrm{sleep}}=0$. For source $k$, define the effective contribution of sensor $i$ as 
    \begin{align}
    \label{eq:individual_coverage} 
        p_{ik,t} = \clip \left( g_{ik,t} \eta(u_{i,t}), 0, 0.95 \right) \chi_{i,t}, 
    \end{align} 
    where $\chi_{i,t}\in[0,1]$ represents physical sensor availability. It is zero for an energy-depleted node and is reduced when the sensor is physically failed. The quantity $p_{ik,t}$ is a bounded coverage score rather than a calibrated probability.

    The resulting source-level coverage score is 
    \begin{align}
    \label{eq:coverage_source} 
        C_{k,t} = 1- \prod_{i=1}^{N} \left( 1-p_{ik,t} \right). 
    \end{align}
    ~\eqref{eq:coverage_source} has a noisy-OR-style interpretation: multiple useful sensing actions increase aggregate coverage while the score remains bounded in $[0,1]$. Importantly, \eqref{eq:individual_coverage} uses the clean physical coupling $g_{ik,t}$ only for simulator-side reward construction and evaluation; it is not available to the decentralized actor.

    We summarize coverage across the $K$ sources as $C_t = \frac{1}{K} \sum_{k=1}^{K} C_{k,t}$.
    The normalization prevents scenarios with more sources from receiving a larger reward merely because more source terms are present.

\subsection{Hard Communication Budget and Lossy Delivery}
\label{subsec:hard_comm}
    Communication is modeled as an executed physical resource rather than only as a reward penalty. Let $B_C \!\in\! [0,1]$ denote the maximum permitted average number of executed transmissions per sensor and time step. For an episode of length $T$, sensor $i$ is initialized with $b_{i,0} \!=\! \left\lfloor B_C T \right\rfloor$
    communication tokens.
    The actor produces the request $c_{i,t}^{\mathrm{req}}$, while the physical execution layer produces 
    \begin{align}
    \label{eq:executed_tx} 
        c_{i,t} \equiv c_{i,t}^{\mathrm{exec}} = c_{i,t}^{\mathrm{req}} \Id\{b_{i,t}>0\} \Id\{e_{i,t}>e_{\min}\}. 
    \end{align}
    Thus, a requested transmission may be blocked because the node has exhausted its token inventory or no longer satisfies the minimum energy condition. Define $c_{i,t}^{\mathrm{blk}} = c_{i,t}^{\mathrm{req}} - c_{i,t}$, which equals one precisely when a requested transmission is rejected by the execution layer.

    The token state evolves according to 
    \begin{align}
    \label{eq:token_update} 
        b_{i,t+1} = b_{i,t} - c_{i,t}. 
    \end{align} 
    A token is consumed when a transmission is executed, irrespective of whether the packet is subsequently delivered. Packet loss, therefore, does not restore a spent token.

    Conditional on the episode-level stress parameters, delivery over edge $(i,j)\in\mathcal{E}$ is represented by
    \begin{align}
    \label{eq:link_delivery} 
        \ell_{ij,t} \sim \operatorname{Bernoulli} \left( (1-p_{\mathrm{edge},t}) (1-p_{\mathrm{loss},t}) \right) 
    \end{align} 
    Thus, delivery succeeds only when the edge remains available and the packet is not lost. Receiver $j$ updates its cache for sender $i$ only when $c_{i,t}=1$ and $\ell_{ij,t}=1$. The cache stores the communicated measurement together with the sender-reported residual energy, noisy health diagnostic, and measurement timestamp/age. If no new packet arrives, the previously received record remains available and becomes progressively stale.

    \begin{proposition}[Hard per-agent communication feasibility] 
    \label{prop:hard_budget} 
        For every sensor $i$, every policy, and every realization of sensing, failure, spoofing, and communication uncertainty, 
        \begin{align}
        \label{eq:pathwise_comm_budget} 
            \sum_{t=0}^{T-1} c_{i,t} \le \left\lfloor B_C T \right\rfloor \le B_C T. 
        \end{align} 
    \end{proposition}
    \begin{proof} 
        From \eqref{eq:executed_tx}, we have $c_{i,t}\in\{0,1\}$ and a transmission can be executed only when $b_{i,t}>0$. \eqref{eq:token_update} therefore preserves $b_{i,t}\ge0$. 
        Telescoping the token dynamics yields $b_{i,T} = b_{i,0} - \sum_{t=0}^{T-1} c_{i,t} \ge0$. 
        Consequently, we can obtain
        \begin{align} 
            \sum_{t=0}^{T-1} c_{i,t} \le b_{i,0} = \left\lfloor B_C T \right\rfloor \le B_C T. 
        \end{align} 
        The result is independent of the policy and of subsequent packet-delivery outcomes. 
    \end{proof}

    Proposition~\ref{prop:hard_budget} distinguishes structural feasibility from a communication penalty. A soft cost may discourage excessive use in expectation, whereas the token dynamics prevent violation of the sensor-side transmission inventory on every realized trajectory.

    
\subsection{Communication-Conditioned Distributed Tracking}
\label{subsec:tracker}
    The tracking module is communication conditioned: local sensing alone does not make a measurement available to the network-level estimator. A sender can contribute only after at least one neighboring receiver has successfully stored one of its transmitted measurements.

    The current system model assumes a lightweight network-level fusion service that aggregates the contents of receiver-side caches. This fusion service is an explicit execution-time abstraction: it has access only to records created by successful communication and never observes clean sensor measurements, true source positions, or true sensor-failure states. Duplicate receiver copies originating from the same sender are collapsed into a single sender-level record before tracking. Consequently, the fusion stage does not create measurements that have not already survived the modeled sensor communication process.

    Let $\mathcal{M}_t \subseteq \mathcal{I}$ denote the set of senders represented by at least one valid receiver-side cache at time $t$. For sender $i\in\mathcal{M}_t$, let $v_{i,t}$, $h_{i,t}$, and $\tau^{\mathrm{msg}}_{i,t}$ denote its communicated measurement, noisy health estimate, and message age after sender-level cache aggregation. The tracker assigns weight
    \begin{align}
    \label{eq:tracker_weight} 
        w_{i,t} = \max \left\{ w_{\min}, v_{i,t} \max \left( 0.15, h_{i,t} \right) \rho^{a_{i,t}} \right\}, 
    \end{align} 
    where $\rho=0.72$. The weight therefore favors strong apparent source activity, healthier sensors, and fresher communicated information. The floor $w_{\min}$ prevents numerical degeneracy when all available evidence is weak.

    Given the represented sensor locations and their weights, the tracker approximately solves the weighted clustering problem 
    \begin{align}
    \label{eq:weighted_tracker_objective} 
        \widehat Z_t 
        &= \{ \hat z_{1,t}, \ldots, \hat z_{K,t} \} \\
        &\, \approx \argmin_{ \{\mu_1,\ldots,\mu_K\} } \sum_{i\in\mathcal{M}_t} w_{i,t} \min_{1\le k\le K} \|p_i-\mu_k\|_2^2. \nonumber
    \end{align} 
    The implementation uses a small fixed number of weighted $K$-means iterations. At cold start, centers are initialized using weighted farthest-point selection; afterward, previous estimated centers initialize the next update. The tracker is intentionally lightweight so that differences among policies primarily reflect which measurements are sensed, communicated, delivered, and retained rather than the capacity of a large learned estimator.

    For a nonempty communication pool, we define the weighted residual as
    \begin{align} 
    \label{eq:tracker_residual}
        \varepsilon_t^{\mathrm{res}} = \frac{ \sum_{i\in\mathcal{M}_t} w_{i,t} \min_k \|p_i-\hat z_{k,t}\|_2 }{ \sum_{i\in\mathcal{M}_t} w_{i,t} }. 
    \end{align} 
    A small residual means that the received measurements are geometrically consistent with the estimated centers, but such consistency does not imply physical correctness. Spoofed or stale measurements can be mutually consistent while supporting an incorrect track.

    We therefore define the tracker-perceived quality 
    \begin{align} 
    \label{eq:perceived_quality} 
        q_t^{\mathrm{perc}} = \exp \Big( - \frac{ \varepsilon_t^{\mathrm{res}} }{ \tau_r } \Big) \min \Big( 1, \frac{ |\mathcal{M}_t| }{ K+2 } \Big), \quad \tau_r=0.24. 
    \end{align} 
    If $\mathcal{M}_t\!=\!\varnothing$, we set $q_t^{\mathrm{perc}}\!=\!0$. The first factor measures internal geometric consistency, while the second reduces confidence when only a small number of senders are represented.

    The fusion service also produces the estimated center set $\widehat Z_t$. The previous-step quantities $q_{t-1}^{\mathrm{perc}}$ and $\widehat Z_{t-1}$ are assumed to be available to sensors as low-rate common task feedback at the next decision epoch. This feedback channel is separate from the action-controlled sensor-to-sensor transmission inventory modeled by $B_C$; accordingly, Proposition~\ref{prop:hard_budget} applies to sensor-side measurement transmissions, not to this assumed control-plane feedback. A fully infrastructure-free realization would additionally require modeling the communication or consensus needed to reproduce this fusion and feedback process.

    Physical tracking performance is evaluated separately against the hidden source positions. Because estimated-center labels are arbitrary, define 
    \begin{align}
    \label{eq:optimal_assignment} 
        \pi_t^\star \in \argmin_{\pi\in S_K} \frac{1}{K} \sum_{k=1}^{K} \left\| z_{k,t} - \hat z_{\pi(k),t} \right\|_2^2, 
    \end{align} 
    where $S_K$ is the permutation group on $K$ elements. Then
    \begin{align} 
        d_t^\star = \frac{1}{K} \sum_{k=1}^{K} \left\| z_{k,t} - \hat z_{\pi_t^\star(k),t} \right\|_2^2, 
    \end{align} 
    and the physical tracking RMSE is $\varepsilon_t^{\mathrm{trk}} = \sqrt{ d_t^\star }$.
    This metric measures actual source-localization error and is unaffected by arbitrary permutations of the tracker labels.

    For reward shaping and interpretation, define $q_t^{\mathrm{true}} = \exp \big( - \frac{ \varepsilon_t^{\mathrm{trk}} }{ \tau_q } \big)$ with $\tau_q=0.22$.
    Thus, $q_t^{\mathrm{true}}=1$ corresponds to exact localization, while increasing physical error decreases quality smoothly toward zero. To complement this smooth measure, we also record a thresholded miss rate, 
    \begin{align}
    \label{eq:miss_fraction} 
        m_t = \frac{1}{K} \sum_{k=1}^{K} \Id \left\{ \left\| z_{k,t} - \hat z_{\pi_t^\star(k),t} \right\|_2 > d_{\mathrm{miss}} \right\}, 
    \end{align} 
    where $d_{\mathrm{miss}}=0.20$. The smooth RMSE term distinguishes small localization improvements, whereas $m_t$ captures catastrophic tracking failures in which an entire source is poorly localized.

    Finally, the false-confidence diagnostic is defined as $f_t = \left[ q_t^{\mathrm{perc}} - q_t^{\mathrm{true}} \right]_+$.
    A large $f_t$ indicates that the communicated evidence appears internally coherent despite poor physical localization. The quantity is reported for analysis only and is never exposed to the decentralized actor because it depends on hidden ground truth.

\subsection{Energy Dynamics}
\label{subsec:energy}
    Let $e_{i,t}\!\in\![0,1]$ denote the normalized residual energy of sensor $i$. The instantaneous cost contains sensing, active-electronics, and transmission components. At the principal operating point, $\epsilon_{\mathrm{low}} \!=\! 0.016$, $\epsilon_{\mathrm{high}} \!=\! 0.044$, $\epsilon_{\mathrm{tx}} \!=\! 0.018$, $\epsilon_{\mathrm{idle}} \!=\! 0.0015$. Let $\epsilon_{i,t}$ be the resulting action-dependent expenditure. Residual energy evolves according to 
    \begin{align}
    \label{eq:energy_dynamics} 
        e_{i,t+1} = \clip \left( e_{i,t} - \epsilon_{i,t} + r_{i,t}^{E}, 0, 1 \right), 
    \end{align} 
    where $ r_{i,t}^{E} = 0.002\, \Id \{ u_{i,t}=\mathrm{sleep}, c_{i,t}=0 \}$
    is the small inactive-state recovery/harvesting term used in the simulator. It is substantially smaller than active sensing and transmission expenditures.

    The network-average instantaneous energy expenditure is $E_t = \frac{1}{N} \sum_{i=1}^{N} \epsilon_{i,t}$.
    A node is considered depleted when its residual energy falls below the execution threshold $e_{\min}$.

\subsection{Team Utility}
\label{subsec:team_reward}
    All agents share a common team reward, 
    \begin{align}
    \label{eq:reward} 
        r_t 
        &=\alpha_q q_t^{\mathrm{true}} + \alpha_c C_t - \alpha_m m_t - \alpha_E E_t - \alpha_C \bar c_t \\ 
        & \quad- \alpha_U \left( 1-q_t^{\mathrm{perc}} \right) - \alpha_D D_t - \alpha_B \bar c_t^{\mathrm{blk}}, \nonumber
    \end{align}
    where $\bar c_t \!=\! \frac{1}{N} \!\sum_{i=1}^{N}\! c_{i,t}$,
    is the executed communication rate, $D_t$ is the fraction of depleted nodes, and $\bar c_t^{\mathrm{blk}} = \frac{1}{N} \sum_{i=1}^{N}c_{i,t}^{\mathrm{blk}}$ is the fraction of requested transmissions that are blocked by energy or token exhaustion.
    
    The reward separates physical task quality from communication-side confidence. The term $q_t^{\mathrm{true}}$ rewards accurate physical localization, while $m_t$ penalizes large source-level failures. Coverage $C_t$ rewards useful spatial sensing patterns, and the energy and communication terms discourage unnecessary resource expenditure. The depletion penalty discourages sacrificing sensors prematurely, whereas $\bar c_t^{\mathrm{blk}}$ penalizes requests that cannot be physically executed.

    The perceived-quality term is assigned a smaller coefficient so that network-visible evidence is encouraged without replacing physical tracking accuracy. In particular, spoofed measurements may increase internal consistency and hence $q_t^{\mathrm{perc}}$, but they cannot directly increase $q_t^{\mathrm{true}}$.

    The coefficients used at the principal operating point are $\alpha_q = 3.0$, $\alpha_c = 0.65$,  $\alpha_m = 1.15$, $\alpha_E = 1.0$, $\alpha_C = 0.35$, $\alpha_U = 0.28$, $\alpha_D = 1.8$, $\alpha_B = 0.05$.
    All reward components are bounded, therefore, the finite-horizon discounted return is also bounded. 
    
    Although the reward already penalizes energy use, the learning problem below also includes an explicit expected energy target. These mechanisms have different roles: the reward shapes efficiency within the operating region, whereas the constraint defines the resource target used by the constrained learning procedure. Whether that target is active at the principal operating point is an empirical question examined separately in the evaluation.


\subsection{Constrained Cooperative Dec-POMDP}
\label{subsec:dec_pomdp}
    The preceding model defines a constrained cooperative Dec-POMDP \cite{bernstein2002,altman1999}, 
    \begin{align}
    \label{eq:dec_pomdp_tuple} 
        \mathfrak{M} = \big\langle \mathcal{I}, \mathcal{S}, \{\mathcal{O}_i\}_{i=1}^{N}, \{\mathcal{A}_i\}_{i=1}^{N}, P, \Omega, r, \mu_0, \gamma, \mathcal{C} \big\rangle, 
    \end{align} 
    where, $\mathcal{I}$ is the sensor set, $\mathcal{S}$ is the global Markov state space, $\mathcal{O}_i$ and $\mathcal{A}_i$ are the local observation and requested-action spaces, $P$ is the environment transition kernel, $\Omega$ is the observation kernel, $r$ is the shared team reward, $\mu_0$ is the initial-state distribution, $\gamma\in(0,1]$ is the discount factor, and $\mathcal{C}$ denotes the resource constraints.

    The global state contains all variables required to make the simulated process Markov, including 
    \begin{align}
    \label{eq:global_state} 
        s_t = \big( Z_t, V_t, e_t, \mathcal{H}i_t, b_t, \mathsf{cache}_t, \mathsf{age}_t, \xi_t \big), 
    \end{align} 
    where $Z_t$ and $V_t$ contain source positions and velocities, $e_t$ contains sensor energies, $\chi_t$ contains true sensor-availability variables, $b_t$ contains communication-token states, and $\mathsf{mem}_t$ collects the persistent variables required by the simulator, including local sensing caches and their ages, receiver-side communication caches, previous action information, and tracker state. The episode-level stress parameters $\xi$ remain fixed while their associated stochastic events evolve over time.
    The simulator state $s_t$ is not supplied directly to either the deployed actor or the centralized critic. Agent $i$ receives only $o_{i,t}\in\mathcal{O}_i$ and executes the shared decentralized policy $\pi_\theta \big( a_{i,t}^{\mathrm{req}} \mid o_{i,t} \big)$.
    Conditional on their local observations, the joint requested-action distribution factorizes as
    \begin{align}
    \label{eq:joint_decentralized_policy} 
        \pi_\theta \left( a_t^{\mathrm{req}} \mid o_t \right) = \prod_{i=1}^{N} \pi_\theta \left( a_{i,t}^{\mathrm{req}} \mid o_{i,t} \right). 
    \end{align} 
    Parameter sharing imposes a common decision rule while allowing different behavior through sensor-specific measurements, locations, communication histories, and resource states.
    The learning objective is 
    \begin{align}
    \label{eq:cmdp_obj} 
        \max_{\theta} \; J(\theta) = \E_{\pi_\theta} \Big[ \sum_{t=0}^{T-1} \gamma^t r_t \Big], 
    \end{align} 
    subject to the expected average energy constraint 
    \begin{align}
    \label{eq:energy_constraint} 
    \E_{\pi_\theta} \Big[ \frac{1}{T} \sum_{t=0}^{T-1} E_t \Big] \le B_E, \quad B_E=0.028, 
    \end{align} 
    and the pathwise communication condition 
    \begin{align}
    \label{eq:final_comm_constraint} 
        \sum_{t=0}^{T-1} c_{i,t} \le \left\lfloor B_C T \right\rfloor, \quad \forall i\in\mathcal{I}. 
    \end{align} 
    TThe two constraints intentionally have different semantics. \eqref{eq:energy_constraint} is an expected operating constraint handled through constrained policy learning, so trajectory-level energy use may vary with episode difficulty. In contrast, \eqref{eq:final_comm_constraint} is enforced directly by the execution dynamics and therefore cannot be violated by any learned policy. 
    The resulting problem asks each sensor to determine when additional sensing and communication justify their physical resource cost while operating from decentralized, potentially corrupted, and communication-limited information. 

\section{Decentralized Local Information}
\label{sec:observation}
    A deployed sensor does not observe the global Dec-POMDP state $s_t$. Instead, sensor $i$ acts from a fixed-dimensional execution-time information vector constructed from four sources: its local sensing context, its own resource and recent-action state, messages that have actually been received from graph neighbors, and low-rate task feedback from the communication-conditioned network-level tracker introduced in Section~\ref{subsec:tracker}. The representation is designed to support decentralized actor execution while keeping the actor input dimension independent of the number of sensors and local graph degree. 
    
    We emphasize that $o_{i,t}$ is an \emph{actor information vector}, not the true Markov state and not an assumed sufficient statistic of the complete local observation history. Source motion, sensor failures, unreceived measurements, and communication outcomes remain only partially observable. One-step action memory, message-age information, and tracker feedback provide limited temporal context but do not remove this partial observability.

    \begin{table*}[h]
    \centering
    \caption{Execution-time information representation of the decentralized actor. All features are normalized to $[0,1]$. 
    }
    \label{tab:observation_features}
    \setlength{\tabcolsep}{5pt}
    \begin{tabular}{p{0.15\textwidth}p{0.1\textwidth}p{0.52\textwidth}}
        \toprule
            \textbf{Group} & \textbf{Feature} & \textbf{Interpretation} \\
        \midrule
        \textbf{Local sensing}
            & $y^{\mathrm{pre}}_{i,t}$
            & Current low-power corrupted preview. \\
            & $\tilde y^{\mathrm{last}}_{i,t}$
            & Most recently acquired active-sensing measurement; may be stale. \\
        \midrule
        \textbf{Local state}
            & $e_{i,t}, \hat h_{i,t}$
            & Residual energy and noisy health diagnostic. \\
            & $p_i^x, p_i^y$
            & Normalized stationary sensor coordinates. \\
            & $\bar u_{i,t-1}, c_{i,t-1}$
            & Previous sensing level and previous executed transmission decision. \\
        \midrule
        \textbf{Received neighbor}
            & $\bar y^{\mathcal{N}}_{i,t}, \bar e^{\mathcal{N}}_{i,t}, \bar h^{\mathcal{N}}_{i,t}$
            & Mean signal, energy, and health over valid receiver-side neighbor caches. \\
            \textbf{information}& $\bar \tau^{\mathcal{N}}_{i,t}$
            & Mean normalized age of valid cached neighbor messages. \\
            & $\phi^{\mathcal{N}}_{i,t}$
            & Fraction of graph neighbors for which a valid received message exists. \\
            & $\nu_{i,t}$
            & Local uncertainty formed from local--neighbor disagreement and information age. \\
        \midrule
        \textbf{Resource/time context}
            & $t/T, \beta_{i,t}$
            & Normalized episode progress and remaining communication-token fraction. \\
        \midrule
        \textbf{Tracking context}
            & $q_{t-1}^{\mathrm{perc}}$
            & Previous tracker confidence computed from communicated measurements only. \\
            & $d_{i,t}^{\mathrm{track}}$
            & Distance from sensor $i$ to the nearest previously estimated source center. \\
        \bottomrule
    \end{tabular}
    \end{table*}

\subsection{Observation Construction}
\label{subsec:observation_construction}
    The shared actor receives 
    \begin{align}
    \label{eq:obs} 
        o_{i,t} 
        &= \big[y^{\mathrm{pre}}_{i,t}, \tilde y^{\mathrm{last}}_{i,t}, e_{i,t}, \hat h_{i,t}, p_i^x, p_i^y, \bar u_{i,t-1}, c_{i,t-1}, \bar y^{\mathcal{N}}_{i,t}, \\ 
        &\bar e^{\mathcal{N}}_{i,t}, \bar h^{\mathcal{N}}_{i,t}, \bar \tau^{\mathcal{N}}_{i,t}, \phi^{\mathcal{N}}_{i,t}, \nu_{i,t}, t/T, \beta_{i,t}, q_{t-1}^{\mathrm{perc}}, d_{i,t}^{\mathrm{track}} \big] \!\in\! [0,1]^{18}. \nonumber
    \end{align} 
    Table~\ref{tab:observation_features} summarizes the resulting information boundary. Local sensing features describe what the node currently observes and remembers; local-state and resource features expose its own operating condition; neighbor features summarize only messages that have survived physical communication; and tracker-derived features provide compact network-level task context from the previous decision epoch. 
    
    The two communication-dependent information paths should be distinguished. Neighbor-cache statistics are available only through direct successful sensor-to-sensor packet delivery. By contrast, $q_{t-1}^{\mathrm{perc}}$ and the previous estimated tracks are produced by the lightweight network-level fusion service defined in Section~\ref{subsec:tracker} and returned as low-rate common task feedback. Neither path exposes hidden physical source state.

\subsection{Local Sensing, Memory, and Resource Context}
\label{subsec:local_context}
    The preview $y^{\mathrm{pre}}_{i,t}$ provides a low-cost but relatively noisy indication of current source activity. In contrast, $\tilde y^{\mathrm{last}}_{i,t}$ stores the most recent measurement generated by an explicit low- or high-fidelity sensing action. The pair therefore lets the actor compare current apparent activity with the most recent measurement for which active sensing energy was expended. 
    
    Sleeping does not erase the local measurement cache. A sensor may consequently retain a potentially useful but aging measurement even when it does not sense at the current step. The freshness of this locally cached measurement enters the uncertainty construction below. 
    
    The variables $e_{i,t}$ and $\hat h_{i,t}$ represent residual energy and the noisy health diagnostic, respectively. The actor does not observe the true binary sensor-failure state, and must therefore act from an imperfect indication of its own reliability.
    The normalized coordinates $p_i^x, p_i^y \!\in\! [0,1]$ allow a parameter-shared policy to produce spatially differentiated behavior. Without location information, two sensors with identical measurement and resource features would induce the same action distribution even if they occupied different regions of the sensing domain.
    
    We additionally provide one-step action memory. Encoding $\mathrm{sleep}=0$, $\mathrm{low}=1$, and $\mathrm{high}=2$, the previous sensing action is normalized as
    \begin{align}
    \label{eq:previous_sense} 
        \bar u_{i,t-1} = \frac{ u_{i,t-1} }{ |\mathcal{A}^S|-1 } = \frac{ u_{i,t-1} }{2}. 
    \end{align}
    Thus, $\bar u_{i,t-1} \in \left\{ 0,\frac{1}{2},1 \right\}$. The communication-memory feature $c_{i,t-1}\in\{0,1\}$ records the previous \emph{executed} transmission rather than the requested action. A blocked request is therefore not represented as though physical transmission had occurred.

    The remaining communication resource is summarized 
    \begin{align}
    \label{eq:token_fraction} 
        \beta_{i,t} = 
        \begin{cases} 
            \displaystyle \frac{b_{i,t}}{b_{i,0}}, & b_{i,0}>0, \\
            0, & b_{i,0}=0.
        \end{cases} 
    \end{align} 
    Together, $\left( \frac{t}{T}, \beta_{i,t} \right)$ provides simple temporal resource context: a given remaining token fraction may justify different communication behavior early and late in an episode.

\subsection{Communication-Conditioned Neighbor Aggregation}
\label{subsec:neighbor_aggregation}
    Neighbor information is obtained exclusively from receiver-side caches created by successful packet delivery. Let 
    \begin{align}
    \label{eq:valid_neighbor_set} 
        \mathcal{V}_{i,t} = \left\{ j\in\mathcal{N}_i: m_{ij,t}^{\mathrm{valid}}=1 \right\} 
    \end{align} 
    denote the subset of physical graph neighbors for which sensor $i$ currently holds a valid receiver-side record.
    
    For a cached scalar quantity $\psi_{j\rightarrow i,t}$, define
    \begin{align}
    \label{eq:neighbor_mean_generic} 
        \overline{\psi}^{\mathcal{N}}_{i,t} = \frac{1}{|\mathcal{V}_{i,t}|} \sum_{j\in\mathcal{V}_{i,t}} \psi_{j\rightarrow i,t}, \quad |\mathcal{V}_{i,t}|>0. 
    \end{align} 
    Applying \eqref{eq:neighbor_mean_generic} to the received signal, residual energy, health, and normalized message age yields $\bar y^{\mathcal N}_{i,t}$, $\bar e^{\mathcal N}_{i,t}$, $\bar h^{\mathcal N}_{i,t}$, and $\bar\tau^{\mathcal N}_{i,t}$.
    
   The fraction of graph neighbors currently represented in the receiver cache is
    \begin{align}
    \label{eq:neighbor_fraction}
        \phi^{\mathcal N}_{i,t}
        =
        \begin{cases}
            \displaystyle
            \frac{|\mathcal V_{i,t}|}{|\mathcal N_i|},
            & |\mathcal N_i|>0,\\[6pt]
            0,
            & |\mathcal N_i|=0.
        \end{cases}
    \end{align}
    This feature is required because an aggregate value alone cannot distinguish absence of received information from a legitimately small communicated measurement.

    When $\mathcal V_{i,t}\!=\!\varnothing$, the implementation uses $\bar y^{\mathcal N}_{i,t} \!=\! 0$, $\bar e^{\mathcal N}_{i,t}\!=\!0$, $\bar h^{\mathcal N}_{i,t}\!=\!0$, $\bar\tau^{\mathcal N}_{i,t}\!=\!0$, $\phi^{\mathcal N}_{i,t}\!=\!0$. The actor can therefore distinguish missing communication through $\phi^{\mathcal N}_{i,t}$ rather than interpreting the default aggregate as a valid low-valued message. 
    
    Mean aggregation also keeps the actor representation independent of node degree. The actor does not receive a separate feature block for each neighbor, so changes in $|\mathcal N_i|$ do not modify the input dimension. This architectural property does not imply invariance to topology: different graphs can still change the distribution, diversity, and freshness of the aggregated messages.

\subsection{Locally Observable Uncertainty}
\label{subsec:local_uncertainty}
    A central sensing decision is whether currently available information appears sufficiently reliable or whether additional acquisition and communication are warranted. We therefore construct a bounded information-availability heuristic from actor-visible quantities only. 
    
    When valid neighbor information exists, define local--neighbor disagreement as $\Delta_{i,t} = \big| y^{\mathrm{pre}}_{i,t} - \bar y^{\mathcal{N}}_{i,t} \big|$.
    Large disagreement may result from source motion, measurement noise, stale neighbor information, local failure, or spoofing. The feature does not attempt to identify which mechanism is responsible.
    Let the normalized age of the most recent locally acquired active measurement be 
    \begin{align}
    \label{eq:local_age} 
        \tau^{\mathrm{loc}}_{i,t} = \frac{ a^{\mathrm{loc}}_{i,t} }{ a^{\mathrm{loc}}_{\max} } \in[0,1]. 
    \end{align} 
    We then define 
    \begin{align}
    \label{eq:local_uncertainty} 
        \!\!\!\nu_{i,t} \!=\! 
        \begin{cases} 
            \!\clip \!\left(0.45\Delta_{i,t} \!+\! 0.30\bar \tau^{\mathcal{N}}_{i,t} \!+\! 0.25\tau^{\mathrm{loc}}_{i,t}, 0,1 \right)\!, & \!\!\!\phi^{\mathcal{N}}_{i,t} \!>\!0, \!\!\\
            \!\clip \!\left(0.65 \!+\! 0.35\tau^{\mathrm{loc}}_{i,t}, 0,1 \right)\!, & \!\!\!\!\phi^{\mathcal{N}}_{i,t}=0. \!\!\!\!
        \end{cases} 
    \end{align} 
    The first branch combines disagreement, communicated-information age, and local-measurement age. The coefficients are fixed feature-engineering parameters and should not be interpreted as learned probabilities or statistically calibrated uncertainty weights. 
    
    The second branch avoids treating the default zero neighbor signal as a real observation. When no valid neighbor cache exists, the actor instead receives a relatively high baseline uncertainty that increases as its own active measurement becomes stale. Thus, $\nu_{i,t}$ is best interpreted as an \emph{information-availability heuristic}, not a posterior variance or a calibrated measure of failure probability. 
    
    Importantly, its computation uses neither the clean field $x_{i,t}$, true source positions, nor the true failure state. It is therefore available at deployment without privileged simulator information.

\subsection{Tracker-Derived Task Context}
\label{subsec:tracker_context}
    The final two features provide compact task-level information from the communication-conditioned tracker. After decision epoch $t-1$, the network-level fusion service produces $q_{t-1}^{\mathrm{perc}}$ and the estimated source-center set
    \begin{align} 
        \widehat Z_{t-1} = \left\{ \hat z_{1,t-1}, \ldots, \hat z_{K,t-1} \right\}. 
    \end{align} 
    As defined in Section~\ref{subsec:tracker}, both quantities depend only on records that have already survived the modeled sensor communication process; they do not contain hidden physical source positions. 
    
    The previous tracker output is assumed to be returned to the sensors as a common low-rate control-plane feedback signal before the next action is selected. This feedback is available during both training and deployment and must therefore be distinguished from privileged CTDE information. It is also separate from the action-controlled sensor-to-sensor transmission budget $B_C$; the latter constrains measurement-sharing actions, while the low-rate tracker feedback is an explicit infrastructure assumption of the current system. 
    
    The scalar $q_{t-1}^{\mathrm{perc}}$ summarizes the tracker confidence derived from currently communicated evidence. It allows the policy to respond when network-visible information appears weak without exposing physical tracking RMSE or true tracking quality. 
    To provide spatial task context without broadcasting the complete tracker state to the actor, sensor $i$ receives only its distance to the nearest previously estimated center,
    \begin{align}
    \label{eq:nearest_track_distance} 
        d_{i,t}^{\mathrm{track}} = \clip \bigg( \frac{ \displaystyle \min_{1\le k\le K} \|p_i-\hat z_{k,t-1}\|_2 }{ \sqrt{2} }, 0, 1 \bigg). 
    \end{align} 
    For the normalized unit-square sensing domain, $\sqrt{2}$ is the maximum Euclidean distance.

    A small $d_{i,t}^{\mathrm{track}}$ means that sensor $i$ lies near a current estimated source center, whereas a larger value means that it lies farther from all current track hypotheses. The pair $\big( q_{t-1}^{\mathrm{perc}}, d_{i,t}^{\mathrm{track}} \big)$, thus, provides compact confidence and spatial-context feedback without revealing physical ground truth.

\subsection{Fixed-Dimensionality and Information Boundary}
\label{subsec:information_boundary}
    The observation construction provides a useful network-size invariance property. 
    \begin{proposition}[Fixed-dimensional decentralized actor input] 
    \label{prop:fixed_actor_input} 
        For any number of sensors $N$ and any local graph degree $|\mathcal{N}_i|$, the actor input satisfies $\dim(o_{i,t})=18$. Moreover, changing $N$ does not require modifying the actor input layer. 
    \end{proposition}
    \begin{proof} 
        All sensor-specific quantities in \eqref{eq:obs} are scalars. Neighbor information of arbitrary cardinality is reduced to the five fixed-dimensional statistics 
        \begin{align} 
            \left( \bar y^{\mathcal{N}}_{i,t}, \bar e^{\mathcal{N}}_{i,t}, \bar h^{\mathcal{N}}_{i,t}, \bar\tau^{\mathcal{N}}_{i,t}, \phi^{\mathcal{N}}_{i,t} \right). 
        \end{align} 
        The remaining features have dimensions independent of $N$. Thus, concatenation always yields 18 scalar inputs. 
    \end{proof}

    This fixed-dimensionality is an architectural prerequisite for the zero-shot $N=12\rightarrow24$ experiments reported later: changing the number of sensors does not require changing the actor input layer or actor parameter count. It is \emph{not} a guarantee of network-size or topology generalization. Sensor density, graph degree, message statistics, and source coverage can all change as the network configuration changes. Team-size transfer is therefore evaluated empirically in Section~\ref{sec:experiments}.
    
    Finally, the actor information boundary is summarized as 
    \begin{align}
    \label{eq:no_privileged_features} 
        o_{i,t} \not\ni \left\{ z_{k,t}, v_{k,t}, x_{i,t}, \chi_{i,t}^{\mathrm{true}}, q_t^{\mathrm{true}}, \varepsilon_t^{\mathrm{trk}} \right\}. 
    \end{align} 
    Thus, true source position and velocity, the clean physical field, true sensor failure state, physical tracking quality, and physical tracking error are excluded from actor execution. Neighbor information is admitted only after successful packet delivery, while tracker-derived context is admitted only as the explicitly modeled low-rate feedback described above. Consequently, the actor cannot obtain improved performance through direct access to hidden simulator truth.

\section{HQ-MAPPO and CTDE Architecture}
\label{sec:architecture}
    HQ-MAPPO follows centralized training with decentralized actor execution. At deployment, every sensor evaluates the same parameter-shared policy using only the execution-time information vector defined in Section~\ref{sec:observation}. During training, a centralized critic processes the unordered set of these sensor information vectors to estimate team value. The critic is discarded after optimization and is never used to select actions.
    
\begin{figure*}[h]
    \centering
    \resizebox{\textwidth}{!}{%
    \begin{tikzpicture}[
        node distance=5mm and 5mm,
        box/.style={draw,
                    rounded corners,
                    align=center,
                    minimum height=9mm,
                    inner xsep=4pt,
                    inner ysep=5pt,
                    font=\large
                    },
        bluebox/.style={box, fill=blue!7},
        greenbox/.style={box, fill=green!8},
        qbox/.style={box, fill=violet!9},
        redbox/.style={box, fill=red!7},
        arr/.style={-{Latex[length=2.5mm]}, line width=1.1pt},
        darr/.style={-{Latex[length=2.5mm]}, dashed, line width=1.1pt}
        ]
        \node[bluebox] (scene)
            {Dynamic $K$-source\\physical environment};
        \node[bluebox, right=of scene] (sensor)
            {Sensor $i$\\local observation\\received-message caches};
        \node[qbox, right=of sensor] (actor)
            {Shared HQ actor\\classical encoder\\$6$-qubit VQC\\classical policy heads};
        \node[greenbox, above right=4mm and 10mm of actor] (sense)
            {Sensing decision\\sleep / low / high};
        \node[greenbox, below right=4mm and 10mm of actor] (comm)
            {Transmission request\\no-TX / TX};
        \node[redbox, right=18mm of actor] (network)
            {Hard token filter\\lossy graph delivery\\receiver-side caches};
        \node[bluebox, right=of network] (tracker)
            {Communication-conditioned\\multi-source tracker};
        \node[greenbox, right=of tracker] (reward)
            {Physical tracking quality\\coverage, energy,\\communication utility};
        \node[redbox, below=16mm of tracker] (critic)
            {Permutation-invariant centralized critic\\mean/max set pooling\\training only};
        \draw[arr] (scene) -- (sensor);
        \draw[arr] (sensor) -- (actor);
        \draw[arr] (actor.east) -- (sense.west);
        \draw[arr] (actor.east) -- (comm.west);
        \draw[arr] (sense.east) -| ([xshift=13mm]network.north);
        \draw[arr] (comm.east) -| ([xshift=15mm]network.south);
        \draw[arr] (network) -- (tracker);
        \draw[arr] (tracker) -- (reward);
        \draw[arr] (reward.south) |- ++(0,-35mm) -| (scene.south);
        \draw[darr] (sensor.south) |- ([yshift=-5mm]critic.west);
        \draw[darr] (reward.south) -- (critic.north);
        \draw[darr] (critic.west) -| (actor.south);
    \end{tikzpicture}%
    }
    \caption{HQ-MAPPO architecture. Solid arrows represent the deployed sensing--communication loop. Dashed arrows denote training-only information flow through the centralized critic.}
    \label{fig:architecture}
    \end{figure*}
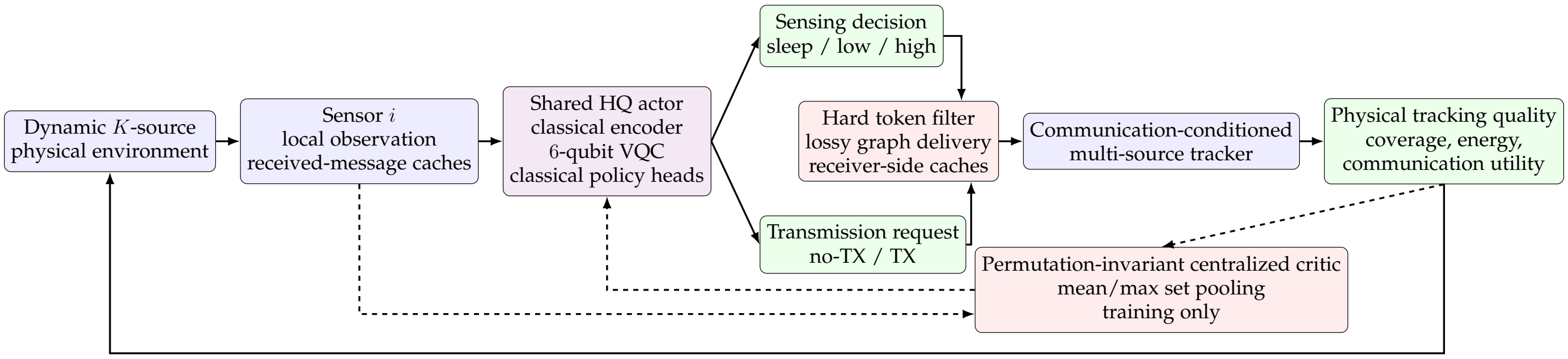

    The execution architecture nevertheless includes the lightweight network-level fusion service defined in Section~\ref{subsec:tracker}. This service operates only on measurements that have already survived the modeled sensor communication process and returns low-rate tracker context for the next decision epoch. It should therefore be distinguished from the centralized critic: the former is an explicitly modeled execution-time system component, whereas the latter is a training-only learning component. Fig.~\ref{fig:architecture} summarizes this separation.
 
\subsection{Parameter-Shared Decentralized Actor}
\label{subsec:shared_actor}
    Let $o_{i,t} \in [0,1]^{d_o}, d_o=18$ denote the decentralized information vector of sensor $i$. HQ-MAPPO uses a single parameter-shared actor $\pi_\theta \big( a_{i,t}^{\mathrm{req}} \mid o_{i,t} \big)$ at every node. Parameter sharing keeps the actor parameter count independent of network size and encourages a common sensing--communication rule whose behavior varies through local measurements, position, resource state, received information, and tracker context rather than through a fixed sensor identity.

    The actor first maps the 18-dimensional observation into a compact classical latent representation: 
    \begin{align}
    \label{eq:classical_encoder_hidden} 
        h_{i,t}^{\mathrm{enc}} = \tanh \left( W_1 o_{i,t} + b_1 \right). 
    \end{align} 
    A second affine transformation generates $Q$ bounded latent angles, given by
    \begin{align}
    \label{eq:angle_encoder} 
        \phi_{i,t} = \pi \tanh \left( W_2 h_{i,t}^{\mathrm{enc}} + b_2 \right) \in [-\pi,\pi]^Q. 
    \end{align}
    The use of $\pi\tanh(\cdot)$ in \eqref{eq:angle_encoder} maps an unconstrained neural activation to a bounded angular domain compatible with rotation-based quantum encoding while retaining smooth differentiability. The classical encoder therefore performs task-dependent compression: $\R^{18} \!\to\! [-\pi,\pi]^Q$ rather than assigning one qubit directly to each raw observation dimension.
    For the main architecture, $Q=6$. Thus, the actor compresses the decentralized sensor information into six latent coordinates before applying the feature map.

    Let $q_{i,t}\in[-1,1]^{2Q}$ denote the resulting quantum feature vector. Rather than replacing the classical representation entirely, HQ-MAPPO uses a residual hybrid construction: 
    \begin{align}
    \label{eq:hybrid_post} 
        h_{i,t}^{\mathrm{post}} = \tanh \left( W_3 
        \begin{bmatrix} 
            o_{i,t}\\ q_{i,t} 
        \end{bmatrix} 
        + b_3 \right). 
    \end{align} 
    The variational layer therefore augments rather than replaces the local information representation. This residual hybrid construction avoids forcing all execution-time information through the six-dimensional latent quantum encoding.
    Two linear heads produce sensing and communication logits,
    \begin{align} 
        \ell^S_{i,t} &= W_S h_{i,t}^{\mathrm{post}} + \beta_S, \label{eq:sensing_logits}\\ 
        \ell^C_{i,t} &= W_C h_{i,t}^{\mathrm{post}} + \beta_C, \label{eq:comm_logits} 
    \end{align} 
    where $\ell^S_{i,t}\in\R^3, \ell^C_{i,t}\in\R^2$. We use $\beta_S$ and $\beta_C$ for the head biases to avoid confusion between the communication-head bias and the communication-budget parameter $B_C$. 
    
    The categorical policies are 
    \begin{align} 
        \pi_\theta^S \left( u_{i,t}\mid o_{i,t} \right) &= \softmax \left( \ell^S_{i,t} \right), \label{eq:sensing_policy}\\ 
        \pi_\theta^C \left( c_{i,t}^{\mathrm{req}} \mid o_{i,t} \right) &= \softmax \left( \ell^C_{i,t} \right). \label{eq:comm_policy} 
    \end{align}
    The joint requested action distribution is factorized as 
    \begin{align}
    \label{eq:factor_policy} 
        \pi_\theta \left( a_{i,t}^{\mathrm{req}} \mid o_{i,t} \right) = \pi_\theta^S \left( u_{i,t}\mid o_{i,t} \right) \, \pi_\theta^C \left( c_{i,t}^{\mathrm{req}} \mid o_{i,t} \right). 
    \end{align}
    This factorization assumes conditional independence of the sampled sensing and communication components given the shared representation $h_{i,t}^{\mathrm{post}}$; it does not make the two decisions behaviorally independent. Both heads depend on the same sensing, resource, communication, and tracking context.
    The corresponding log probability is additive,
    \begin{align}
    \label{eq:factor_logprob} 
        \log \!\pi_\theta \!\left( a_{i,t}^{\mathrm{req}} \!\mid\! o_{i,t} \right) \!=\! \log \!\pi_\theta^S \!\left( u_{i,t} \!\mid\! o_{i,t} \right) \!+\! \log \!\pi_\theta^C \!\left( c_{i,t}^{\mathrm{req}} \!\mid\! o_{i,t} \right), \!\!\!
    \end{align} 
    which is used directly by the PPO objective in Section~\ref{sec:training}.

\subsection{Variational Quantum Feature Map}
\label{subsec:vqc}
    The hybrid component of the actor is a shallow parameterized quantum circuit that maps the encoded vector 
    \begin{align} 
        \phi_{i,t} = \left( \phi_{i,t,1}, \ldots, \phi_{i,t,Q} \right) 
    \end{align} 
    to a $2Q$-dimensional expectation-value feature vector. Starting from $\ket{0}^{\otimes Q}$ the classical latent angles are encoded through local $R_Y$ rotations: 
    \begin{align}
    \label{eq:quantum_encoder} 
        U_{\mathrm{enc}} \left( \phi_{i,t} \right) = \bigotimes_{q=1}^{Q} R_Y \left( \phi_{i,t,q} \right), 
    \end{align} 
    giving $\ket{\psi^{(0)}_{i,t}} = U_{\mathrm{enc}} \left( \phi_{i,t} \right) \ket{0}^{\otimes Q}$.
    For each variational layer $\ell=1,\ldots,L$ we apply trainable single-qubit rotations 
    \begin{align}
    \label{eq:local_quantum_layer} 
        U_{\mathrm{loc}}^{(\ell)} = \bigotimes_{q=1}^{Q} R_Z \big( \vartheta_{\ell q}^{z} \big) R_Y \big( \vartheta_{\ell q}^{y} \big). 
    \end{align} 
    Since operators act from right to left, \eqref{eq:local_quantum_layer} corresponds to an $R_Y$ rotation followed by an $R_Z$ rotation on each qubit.

    Pairwise latent interactions are introduced through 
    \begin{align}
    \label{eq:rzz_layer} 
        U_{ZZ}^{(\ell)} = \prod_{(q,r)\in\mathcal{E}_Q} R_{ZZ} \left( \vartheta_{\ell,qr}^{zz} \right), 
    \end{align} 
    with $R_{ZZ}(\gamma) = \exp \Big( -\frac{\mathrm{i}\gamma}{2} Z_q Z_r \Big)$.
    The latent interaction graph is a ring, 
    \begin{align}
    \label{eq:quantum_ring} 
        \mathcal{E}_Q = \{ (1,2), (2,3), \ldots, (Q-1,Q), (Q,1) \}. 
    \end{align} 
    For $Q=6$, this gives six pairwise edges. The ring provides a sparse and uniform interaction pattern: every latent coordinate participates in exactly two neighboring couplings, while the number of two-qubit interactions grows linearly rather than quadratically with $Q$.

    To avoid ambiguity in circuit ordering, we define the variational state recursively: 
    \begin{align}
    \label{eq:vqc_recursion} 
        \ket{\psi^{(\ell)}_{i,t}} = U_{ZZ}^{(\ell)} U_{\mathrm{loc}}^{(\ell)} \ket{\psi^{(\ell-1)}_{i,t}}, \quad \ell=1,\ldots,L. 
    \end{align} 
    The output state is, therefore, $\ket{\psi_{i,t}} = \ket{\psi^{(L)}_{i,t}}$.
    The experiments use $L=2$. The circuit is not used to produce a discrete quantum measurement outcome directly. Instead, it acts as a differentiable feature map. We measure the single-qubit observables $Z_q, q=1,\ldots,Q$ and the same ring-structured pair observables $Z_qZ_r, (q,r)\in\mathcal{E}_Q$. Hence,
    \begin{align}
    \label{eq:readout} 
        \mathbf q_{i,t} \!=\! \Big[\langle Z_1\rangle, \ldots, \langle Z_Q\rangle, \{ \langle Z_qZ_r\rangle \}_{(q,r)\in\mathcal{E}_Q} \Big] \!\in\! [-1,1]^{2Q}. 
    \end{align} 
    For $Q=6$ the quantum feature dimension is thus $2Q=12$.

    The local $Z$ expectations describe transformed single-coordinate structure, while the $ZZ$ observables expose pairwise structure along the latent interaction graph. Importantly, however, the presence of a $ZZ$ readout does not by itself imply a nonseparable representation. For a product state, 
    \begin{align}
    \label{eq:product_readout_reminder} 
        \langle Z_qZ_r\rangle = \langle Z_q\rangle \langle Z_r\rangle. 
    \end{align} 
    The exact classical surrogate in Section~\ref{sec:mechanism} exploits this factorization. The relevant mechanism question is therefore whether the trainable nonseparable coupling produced by the active $R_{ZZ}$ layer adds useful structure beyond the controlled factorized representations.

\subsection{Effective Interaction Structure}
\label{subsec:terminal_redundancy}
    The adopted diagonal readout also reveals an architectural redundancy that is important for interpreting the effective parameter count of the circuit. Consider the final layer. After its $R_Y$ rotations, the remaining $R_Z$ and $R_{ZZ}$ gates are diagonal in the computational basis. Define 
    \begin{align}
    \label{eq:terminal_diagonal_block} 
        D^{(L)} = U_{ZZ}^{(L)} \bigotimes_{q=1}^{Q} R_Z \left( \vartheta_{Lq}^{z} \right). 
    \end{align} 
    Every readout observable used in \eqref{eq:readout} is also diagonal in the computational basis. Therefore, for $O \in \left\{ Z_q, Z_qZ_r \right\}$ we have $[D^{(L)},O]=0$.
    It follows that 
    \begin{align}
    \label{eq:terminal_invariance} 
        \langle\psi| D^{(L)\dagger} O D^{(L)} |\psi\rangle = \langle\psi| O |\psi\rangle.
    \end{align}

    Hence, the final $R_Z$ rotations and final $R_{ZZ}$ ring do not affect the exact $Z/ZZ$ feature vector. Their parameters are functionally inactive for the present readout. The complete proof and its implications for the mechanism controls are developed in Section~\ref{sec:mechanism}; here, the result is important because it identifies the \emph{active} interaction structure of the reported depth-two circuit.

    For $Q=6$ and $L=2$, the nominal circuit contains $2LQ = 24$ local-rotation parameters and $L|\mathcal{E}_Q| = 12$ $R_{ZZ}$ parameters. However, the final six $R_Z$ parameters and final six $R_{ZZ}$ parameters are unobservable under the adopted readout. Accordingly, only the first-layer six $R_{ZZ}$ couplings provide active trainable pairwise interactions.


\subsection{Permutation-Invariant Centralized Critic}
\label{subsec:critic}
    During centralized training, the critic evaluates the team from the unordered set of decentralized sensor representations, 
    \begin{align}
    \label{eq:critic_input_set} 
        O_t = \{ o_{1,t}, \ldots, o_{N,t} \}. 
    \end{align} 
    Importantly, $O_t$ contains the same execution-time information vectors used by the actors; the critic in this work is not given hidden source positions, clean physical fields, or true failure indicators.

    Each observation is processed by the shared embedding
    \begin{align}
    \label{eq:critic_embedding} 
        h_{i,t} = f_\psi \left( o_{i,t} \right) \in\R^{d_h}. 
    \end{align} 
    The resulting embeddings are aggregated using
    \begin{align} 
    \label{eq:critic_mean_critic_max}
        h_t^{\mathrm{mean}} = \frac{1}{N} \sum_{i=1}^{N} h_{i,t}, \quad
        h_t^{\mathrm{max}} = \max_{i=1,\ldots,N} h_{i,t},
    \end{align} 
    where the maximum in \eqref{eq:critic_mean_critic_max} is taken elementwise.
    The value estimate is then given by
    \begin{align}
    \label{eq:deepsets_critic} 
        V_\psi(O_t) = \rho_\psi \left( 
        \begin{bmatrix} 
            h_t^{\mathrm{mean}}\\ 
            h_t^{\mathrm{max}} 
        \end{bmatrix} 
        \right). 
    \end{align} 
    Both aggregation operators are symmetric, so $V_\psi(O_t)$ is invariant to permutations of sensor ordering. Mean pooling captures typical network conditions on a scale normalized by team size, whereas max pooling preserves salient extremes such as unusually high uncertainty or severe local resource depletion. This construction follows the general permutation-invariant set-processing principle of \cite{zaheer2017}.

    \begin{proposition}[Permutation-invariant centralized value function] 
    \label{prop:permutation} 
    For any permutation $\sigma: \{1,\ldots,N\} \rightarrow \{1,\ldots,N\}$ the centralized value estimate satisfies 
    \begin{align}
    \label{eq:critic_permutation} 
        V_\psi \left( o_{\sigma(1),t}, \ldots, o_{\sigma(N),t} \right) = V_\psi \left( o_{1,t}, \ldots, o_{N,t} \right). 
    \end{align} 
    \end{proposition}
    \begin{proof} 
        Because the same embedding function $f_\psi$ is applied independently to every sensor, permuting the observations only permutes the resulting embeddings. Arithmetic mean and elementwise maximum are symmetric functions, so $h_t^{\mathrm{mean}}$ and $h_t^{\mathrm{max}}$ are unchanged by any permutation. Their concatenation is therefore unchanged, and the deterministic map $\rho_\psi$ produces the same value estimate. 
    \end{proof}

    Permutation invariance should not be confused with network-size generalization. \eqref{eq:deepsets_critic} is \emph{architecturally compatible} with different values of $N$, because neither pooled statistic changes dimension when sensors are added or removed. Likewise, the decentralized actor always maps a single 18-dimensional observation to an action distribution and therefore has parameter dimension independent of $N$. These properties make zero-shot evaluation at a different sensor count possible, but they do not guarantee that performance will remain unchanged because the distribution of observations and aggregate network conditions may shift.

    \begin{proposition}[Size-compatible decentralized execution] 
    \label{prop:size_compatible_actor}
        Let $P_\theta$ denote the number of trainable parameters in the shared actor. For any network size $N$, $P_\theta$ is unchanged, and one deployment step requires $N$ evaluations of the same mapping 
        \begin{align}
        \label{eq:actor_mapping} 
            \pi_\theta: \R^{18} \rightarrow \Delta(\mathcal{A}^S) \times \Delta(\mathcal{A}^C). 
        \end{align} 
    \end{proposition}
    \begin{proof} 
        The actor receives one fixed-dimensional observation at a time and contains no layer whose input or output dimension depends on the number of sensors. Parameter sharing, therefore, leaves the actor parameter count unchanged when $N$ changes. Increasing the network size changes only the number of times the same actor must be evaluated. 
    \end{proof}

    Together with Proposition~\ref{prop:fixed_actor_input}, this property provides the architectural basis for the zero-shot $N_{\mathrm{train}}=12$ to $N_{\mathrm{test}}=24$ evaluation reported later.

\subsection{Architecture-Level Information Boundary}
\label{subsec:architecture_boundary}
    The architecture separates three information roles. During decentralized actor execution, sensor $i$ uses only $o_{i,t}$ and the shared parameters $\theta$. It does not receive other agents' raw observations, the critic representation, hidden source positions, clean physical fields, true sensor status, or physical tracking error. Neighbor-dependent features arise only from packets that have successfully passed through the communication process of Section~\ref{sec:system}. 
    
    The low-rate tracker context contained in $o_{i,t}$ is an explicit execution-time system assumption rather than privileged CTDE information. It is produced by the network-level fusion service using previously communicated evidence, as described in Sections~\ref{subsec:tracker} and \ref{subsec:tracker_context}. Finally, the centralized critic $V_\psi(O_t)$ is used only during training to improve team-level value estimation. It does not select actions and is removed after optimization. HQ-MAPPO therefore does not require a centralized critic, global simulator state, or unrestricted neural inter-agent communication at deployment. Coordination is executed through local shared policies, physically delivered neighbor information, and the explicitly modeled low-rate tracker-feedback channel.

\section{Classical Mechanism Controls and Effective Circuit Analysis}
\label{sec:mechanism}
    The purpose of this section is not to establish that an entangling quantum circuit is intrinsically superior to a classical model. Rather, we identify which components of the hybrid actor can be reproduced exactly by classical computation, which nominal circuit parameters are actually observable under the adopted readout, and how a nonterminal $R_{ZZ}$ coupling can modify the measured representation. These distinctions are essential for interpreting the empirical comparisons in Section~\ref{sec:experiments}.

\subsection{Exact Classical Surrogate of the Separable Circuit}
\label{subsec:product_surrogate}
    We first remove all two-qubit interactions by setting $U_{ZZ}^{(\ell)} = I, \ell=1,\ldots,L$. Because every remaining operation acts independently on individual qubits, the quantum state remains separable at every circuit depth: 
    \begin{align}
    \label{eq:separable_state} 
        \ket{\psi} = \bigotimes_{q=1}^{Q} \ket{\psi_q}. 
    \end{align}
    Consequently, the state of each qubit can be represented exactly by a a three-dimensional Bloch vector 
    \begin{align}
    \label{eq:bloch_vector} 
        r_q = \left( x_q,y_q,z_q \right) \in\R^3. 
    \end{align} 
    Starting from $\ket{0}$ the $R_Y(\phi_q)$ data encoder produces 
    \begin{align}
    \label{eq:encoded_bloch} 
        r_q^{(0)} = \left( \sin\phi_q, 0, \cos\phi_q \right). 
    \end{align} 
    Thus, the encoded quantum state has an immediate classical geometric representation on the Bloch sphere.

    The subsequent trainable rotations correspond to ordinary rotations of this three-dimensional vector. Under $R_Y(\alpha)$ the Bloch coordinates evolve as 
    \begin{align}
    \label{eq:bloch_ry} 
        x_q' \!=\! x_q \! \cos\!\alpha \!+\! z_q \! \sin\!\alpha, \, y_q' \!=\! y_q, \, z_q' \!=\! - x_q\! \sin\!\alpha \!+\! z_q \!\cos\!\alpha, 
    \end{align} 
    whereas $R_Z(\beta)$ gives 
    \begin{align}
    \label{eq:bloch_rz} 
        x_q' \!=\! x_q \cos\!\beta \!-\! y_q \sin\!\beta, \, y_q' \!=\! x_q \sin\!\beta \!+\! y_q \cos\!\beta, \, z_q' \!=\! z_q. 
    \end{align} 
    \eqref{eq:bloch_ry}--\eqref{eq:bloch_rz} therefore allow the complete no-entanglement circuit to be propagated without constructing a $2^Q$-dimensional statevector.

    \begin{proposition}[Exact classical equivalence of the separable feature map] 
    \label{prop:product} 
        For the no-entanglement circuit and the $Z/ZZ$ readout in \eqref{eq:readout}, classical Bloch-vector propagation produces exactly the same noiseless feature vector as ideal statevector simulation, up to floating-point arithmetic. 
    \end{proposition}
    \begin{proof} 
        Without an entangling operation, the factorization \eqref{eq:separable_state} is preserved under every variational layer. The Bloch-vector updates in \eqref{eq:bloch_ry}--\eqref{eq:bloch_rz} exactly reproduce the action of the single-qubit rotations. Therefore, 
        \begin{align} 
            \langle Z_q\rangle = z_q. 
        \end{align} 
        For a pair of distinct qubits, 
        \begin{align}
        \label{eq:product_zz_factorization} 
            \langle Z_qZ_r\rangle = \bra{\psi_q} Z_q \ket{\psi_q} \, \bra{\psi_r} Z_r \ket{\psi_r} = z_qz_r. 
        \end{align} 
        These quantities are precisely the components of \eqref{eq:readout}; hence the two implementations yield identical feature vectors. 
    \end{proof}

    The result is stronger than the statement that the separable circuit is ``classically simulable.'' It provides an \emph{exact functionally matched control}. If the classical encoder, Bloch-vector rotations, post-processing network, and policy heads are initialized with the same parameters as the no-entanglement statevector actor, then both actors implement the same mapping from observation to action probabilities. 
    
    \begin{corollary}[Exact actor-level equivalence] 
    \label{cor:actor_equivalence} 
        Let $\pi_{\theta}^{\mathrm{sep}}$ denote the no-entanglement statevector actor and $\pi_{\theta}^{\mathrm{Bloch}}$ the analytic surrogate with identical classical and rotation parameters. Under exact arithmetic, 
        \begin{align} 
            \pi_{\theta}^{\mathrm{sep}} \left( a\mid o \right) =  \pi_{\theta}^{\mathrm{Bloch}} \left( a\mid o \right) 
        \end{align} 
        for every decentralized observation $o$ and every requested action $a$. 
    \end{corollary}

    In the implementation, the same latent-rotation parameters are explicitly copied between the two realizations before the equivalence test. The maximum absolute feature discrepancy in the reported numerical check is $4.768\times10^{-7}$,
    which is consistent with single-precision floating-point arithmetic. 
    
    This control has an important implication for empirical interpretation. Independent PPO training runs of the two realizations may eventually diverge because extremely small numerical differences can alter sampled trajectories and subsequent optimization. Such divergence does not imply a different representational hypothesis class. Therefore, the separable statevector model cannot by itself provide evidence for a quantum-specific representation effect.

\subsection{Nominally structured trigonometric Control}
\label{subsec:trig_control}
    Exact equivalence addresses the separable quantum circuit, but it does not test whether periodic nonlinear feature warping alone is sufficient to obtain similar policy behavior. We therefore introduce a second classical control whose latent representation contains trainable periodic nonlinearities but no quantum-state simulation. 
    
    Let $h_q^{(0)} = \phi_q$. At layer $\ell$, coordinate $q$ is transformed according to 
    \begin{align}
    \label{eq:trig} 
        h_q^{(\ell)} = h_q^{(\ell-1)} + \tanh \left( \mu_{\ell q} \right) \sin \left( h_q^{(\ell-1)} + \varphi_{\ell q} \right). 
    \end{align} 
    The bounded factor $\tanh(\mu_{\ell q})$ controls the magnitude of the nonlinear perturbation, while $\varphi_{\ell q}$ acts as a trainable phase shift. The residual term $h_q^{(\ell-1)}$ preserves the original coordinate while allowing repeated nonlinear warping across depth. 
    
    The final scalar features are $z_q = \cos \left( h_q^{(L)} \right)$
    together with the same ring pair products $z_qz_r, (q,r)\in\mathcal{E}_Q$.
    Thus, the trigonometric control has the same $2Q$-dimensional output structure as the VQC. For $Q=6$ and $L=2$, the layer contains $2LQ = 24$ trainable warp parameters, matching the \emph{nominal} number of trainable single-qubit $R_Y/R_Z$ angles in the original separable circuit. All remaining actor components are kept unchanged.

    This control is therefore \emph{nominally parameter matched} at the level of stored local transformation parameters, but not at the level of functionally active parameters. The pruning analysis below shows that six terminal $R_Z$ parameters are unobservable under the adopted readout. The trigonometric model should consequently be interpreted as a structured periodic nonlinear control, not as the decisive interaction-matched classical baseline.

\subsection{Interaction Mechanism of a Nonterminal $R_{ZZ}$ Gate}
\label{subsec:rzz_mechanism}
    The presence of an entangling-capable gate does not by itself imply that the gate changes the measured policy features. Its effect depends jointly on the circuit ordering and the selected observables. We therefore analyze a single nonterminal $R_{ZZ}$ coupling in the Heisenberg picture.
    
    For qubits $i$ and $j$, define 
    \begin{align}
    \label{eq:pair_rzz} 
        U_{ij}(\gamma) = \exp \Big( -\frac{\mathrm{i}\gamma}{2} Z_iZ_j \Big). 
    \end{align} 
    Suppose a downstream local rotation $R_Y(\alpha)$ acts on qubit $i$. The measured $Z_i$ observable transforms as 
    \begin{align}
    \label{eq:ry_heisenberg} 
        R_Y^\dagger(\alpha) Z_i R_Y(\alpha) = \cos\alpha\,Z_i - \sin\alpha\,X_i. 
    \end{align}
    The pairwise interaction then conjugates $X_i$ according to 
    \begin{align}
    \label{eq:rzz_x} 
        U_{ij}^{\dagger}(\gamma) X_i U_{ij}(\gamma) = \cos\gamma\,X_i - \sin\gamma\,Y_iZ_j. 
    \end{align} 
    Combining the two transformations \eqref{eq:ry_heisenberg} and \eqref{eq:rzz_x} yields 
    \begin{align} 
    \label{eq:interaction_observable} 
        & U_{ij}^{\dagger}(\gamma) R_Y^\dagger(\alpha) Z_i R_Y(\alpha) U_{ij}(\gamma) \nonumber\\ 
        &\qquad= \cos\alpha\,Z_i - \sin\alpha\cos\gamma\,X_i + \sin\alpha\sin\gamma\,Y_iZ_j. 
    \end{align} 
    The final term, $\sin\alpha\sin\gamma\,Y_iZ_j$ is controlled by the trainable coupling angle $\gamma$ and jointly depends on two latent coordinates after expectation over the preceding encoded state. Thus, a nonterminal $R_{ZZ}$ gate can create a trainable cross-coordinate contribution to the measured feature map.

    This result explains why the first-layer $R_{ZZ}$ ring can affect the policy representation even though both $R_{ZZ}$ itself and the adopted $Z/ZZ$ readout are diagonal in the computational basis: the subsequent noncommuting $R_Y$ rotation converts the pair coupling into an observable contribution.

    This calculation explains why the \emph{nonterminal} $R_{ZZ}$ ring can modify the policy representation even though both the entangler and the final readout are diagonal in the computational basis. The downstream $R_Y$ rotation fails to commute with the interaction-induced observable and converts the pair coupling into a measurable contribution. 
    
    \begin{remark}[Interpretation of the interaction term] 
    \label{rem:interaction_scope} 
        \eqref{eq:interaction_observable} establishes a functional interaction mechanism, not a quantum computational advantage and not a claim that every learned state is necessarily entangled. Classical neural, trigonometric, graph-based, and explicit pairwise models can also realize cross-coordinate interactions. The appropriate stronger control is therefore a classical model matched to the active ring topology and effective interaction-parameter budget.
    \end{remark}
    
    
\subsection{Terminal-Block Pruning and Active Parameter Count}
\label{subsec:pruning}
    The same observable analysis reveals that part of the nominal depth-two circuit is exactly redundant. After the final $R_Y$ rotations, define the terminal diagonal block 
    \begin{align}
    \label{eq:terminal_block} 
        D^{(L)} = U_{ZZ}^{(L)} \bigotimes_{q=1}^{Q} R_Z \left( \vartheta_{Lq}^{z} \right). 
    \end{align} 
    Every observable in the adopted readout is diagonal in the computational basis. Consequently, $\left[ D^{(L)}, O \right] = 0$ for 
    \begin{align} 
        O \in \{Z_q\}_{q=1}^{Q} \cup \{ Z_qZ_r: (q,r)\in\mathcal E_Q \}. 
    \end{align}
    
    \begin{proposition}[Exact terminal diagonal-block pruning] 
    \label{prop:prune} 
        For every observable used by the actor readout, 
        \begin{align}
        \label{eq:terminal_prune_identity} 
            D^{(L)\dagger} O D^{(L)} = O. 
        \end{align} 
        Consequently, removing the final $R_Z$ rotations and final $R_{ZZ}$ ring leaves every exact feature in \eqref{eq:readout} unchanged. 
    \end{proposition}
    \begin{proof} 
        Because $D^{(L)}$ and $O$ are diagonal in the same basis, so they commute,
        $D^{(L)}O = OD^{(L)}$.
        Using unitarity, we can obtain $D^{(L)\dagger} O D^{(L)} = D^{(L)\dagger} D^{(L)} O = O$.
    \end{proof}

    For the implemented $Q=6, L=2$ architecture, the distinction between stored and functionally active variational parameters is summarized in Table~\ref{tab:active_quantum_parameters}.

    \begin{table}[h] 
    \centering 
    \caption{Stored and functionally active variational parameters for the depth-two, six-qubit $Z/ZZ$-readout circuit.} 
    \label{tab:active_quantum_parameters} 
    \begin{tabular}{lcc} 
    \hline 
        \textbf{Parameter group} & \textbf{Stored} & \textbf{Active} \\ 
    \hline 
        $R_Y$ rotations & 12 & 12 \\ $R_Z$ rotations & 12 & 6 \\ $R_{ZZ}$ interactions & 12 & 6 \\ 
    \hline 
        Entangling VQC total & 36 & 24 \\ Separable VQC total & 24 & 18 \\ 
    \hline 
    \end{tabular} 
    \end{table}

    All twelve $R_Y$ angles remain observable because each is followed by either a later noncommuting transformation or measurement. By contrast, the six terminal $R_Z$ angles and six terminal $R_{ZZ}$ angles are unobservable under the adopted diagonal readout. The depth-two circuit therefore admits the exactly equivalent realization
    \begin{align}
    \label{eq:pruned_circuit} 
        U_{\mathrm{pruned}} = U_Y^{(2)} U_{ZZ}^{(1)} U_Z^{(1)} U_Y^{(1)} U_{\mathrm{enc}}, 
    \end{align} 
    where $U_Y^{(\ell)} = \bigotimes_{q=1}^{Q} R_Y \big( \vartheta_{\ell q}^{y} \big), U_Z^{(\ell)} = \bigotimes_{q=1}^{Q} R_Z \big( \vartheta_{\ell q}^{z} \big)$

    Two consequences are important. First, the original implementation stores twelve $R_{ZZ}$ parameters, but only $|\mathcal{E}_Q| = 6$ trainable pair-interaction parameters can influence the exact actor features. Thus, the appropriate post-pruning classical interaction control should contain six active ring-interaction parameters, not twelve. 
    
    Second, stored and active parameter counts answer different questions. Stored counts reproduce the exact implemented model, whereas active counts describe the effective readout-dependent variational parameterization. We therefore report stored actor size when documenting implementation cost and use active counts when discussing mechanism controls. 
    
    Proposition~\ref{prop:prune} establishes exact forward equivalence for a fixed trained model. Training the analytically pruned circuit from scratch is a separate optimization experiment. Although the removed parameters cannot alter the exact forward map, changing the optimization parameterization can modify optimizer state, numerical trajectories, and stochastic training dynamics. Forward equivalence should therefore not be conflated with from-scratch training equivalence.

\subsection{Classical Simulation Complexity}
\label{subsec:simulation_complexity}
    The exact classical surrogate also clarifies the difference between a compact trainable representation and classical computational efficiency. For a batch of $B$ observations, an ideal statevector simulator stores $\mathcal{O} \left( B2^Q \right)$ complex amplitudes. Applying $L$ layers containing $\mathcal{O}(Q+|\mathcal{E}_Q|)$ one- and two-qubit gates gives a leading operation count on the order of 
    \begin{align}
    \label{eq:statevector_complexity} 
        \mathcal{O} \left( BL \left( Q+|\mathcal{E}_Q| \right) 2^Q \right). 
    \end{align} 
    The separable Bloch surrogate instead stores only one three-dimensional vector per qubit, yielding $\mathcal{O}(BQ)$ memory complexity. Its rotation propagation and ring-product readout require approximately 
    \begin{align}
    \label{eq:bloch_complexity} 
        \mathcal{O} \left( BLQ + B|\mathcal{E}_Q| \right) 
    \end{align} 
    arithmetic operations.

    These expressions explain why the analytic surrogate is substantially faster than statevector simulation on the classical hardware used in this study. They also clarify that the small number of variational parameters in a VQC does not imply lower classical simulation cost. The experimental runtime comparison is therefore reported as an implementation property rather than as evidence of computational acceleration.

\subsection{Hierarchy of Mechanism Claims}
\label{subsec:mechanism_hierarchy}

    The preceding analysis supports a hierarchy of increasingly strong interpretations. First, $\mathrm{VQC}_{\mathrm{sep}}\equiv\mathrm{Bloch}_{\mathrm{sep}}$ establishes exact functional equivalence of the separable noiseless feature map.
    Second, a performance difference $J_{\mathrm{RZZ}}>J_{\mathrm{sep}}$ can support the conclusion that the $R_{ZZ}$-coupled representation provides a useful trainable interaction structure relative to the exact separable control. Because the separable readout already contains factorized terms $z_qz_r$, this comparison should not be described simply as ``interaction versus no interaction.'' It distinguishes the RZZ-coupled feature map from a factorized pair-product representation.
    Third, attributing that benefit specifically to the quantum realization requires comparison with an equally structured classical interaction model, for example $J_{\mathrm{RZZ}}>J_{\mathrm{classical\mbox{-}pair}}$ where the classical model matches the six active ring couplings and the relevant surrounding actor architecture.

    Such a comparison is a necessary stronger mechanism control, but even a positive result would not by itself establish quantum computational advantage, hardware advantage, or asymptotic classical intractability. It would instead provide stronger evidence that the particular $R_{ZZ}$ realization offers a useful functional inductive bias beyond an explicitly interaction-matched classical alternative. 
    
    Accordingly, the current mathematical analysis establishes exact separable equivalence, an observable mechanism by which a nonterminal $R_{ZZ}$ coupling can affect the measured representation, and the six-parameter active interaction budget. The empirical results in Section~\ref{sec:experiments} should be interpreted within this hierarchy.
\section{Constrained HQ-MAPPO Training}
\label{sec:training}
    HQ-MAPPO is optimized in two stages. A behavior-cloning (BC) warm start first initializes the shared actor in a region that produces nondegenerate sensing and communication behavior. The actor is then fine-tuned using MAPPO with centralized value estimation, generalized advantage estimation (GAE), PPO clipping, and adaptive resource prices. The learning procedure does not replace the hard communication-feasibility mechanism of Section~\ref{subsec:hard_comm}: the actor selects a \emph{requested} transmission, whereas the execution layer determines whether that request can be physically executed.

\subsection{Behavior-Cloning Warm Start}
\label{subsec:bc}
    Early policy optimization is difficult because a poorly initialized actor can collapse toward low-cost but uninformative behavior. For example, repeatedly selecting $u_{i,t}=\mathrm{sleep}$ avoids immediate sensing expenditure but generates trajectories containing little evidence about useful sensing--communication coordination. 
    
    We therefore use BC only as an initialization procedure. Demonstrations are generated from a mixture of the hand-designed Greedy controller described in Section~\ref{sec:experiments} and exploratory random actions. At each demonstration decision, the Greedy action is selected with probability $\rho_{\mathrm{BC}} = 0.60$ and a random action is used otherwise. This mixture broadens the state distribution observed during pretraining and reduces dependence on a narrow expert-induced trajectory distribution.

    For a demonstration $\left( o, a^S, a^{C,\mathrm{req}} \right)$ the supervised loss is 
    \begin{align}
    \label{eq:bc_loss} 
        \mathcal{L}_{\mathrm{BC}} \!=\! - w^S_{a^S} \log \!\pi_\theta^S \!\!\left( a^S \!\mid\! o \right) \!-\! w^C_{a^{C,\mathrm{req}}} \log \!\pi_\theta^C \!\!\left( a^{C,\mathrm{req}} \!\mid\! o \right), 
    \end{align} 
    where the class weights compensate for imbalanced sensing and communication labels. This prevents the supervised objective from being dominated by frequent low-cost or no-transmission actions.
    
    The principal configuration performs 60 BC optimization steps, with three data-collection episodes per step. The resulting BC policy is retained as a separate evaluation checkpoint; it is not treated as the final HQ-MAPPO policy. This allows the contribution of subsequent reinforcement-learning fine-tuning to be measured directly.

\subsection{Adaptive Resource Pricing}
\label{subsec:lagrangian}
    Section~\ref{subsec:dec_pomdp} defines the expected finite-horizon energy target 
    \begin{align} 
    \label{eq:training_energy_constraint} 
        G_E(\theta) = \E_{\pi_\theta} \bigg[ \frac{1}{T} \sum_{t=0}^{T-1} E_t \bigg] \le B_E. 
    \end{align}
    Motivated by primal--dual optimization for constrained Markov decision processes \cite{altman1999}, we associate a nonnegative adaptive energy price $\lambda_E$ with deviations from this target. 
    
    The communication resource has different semantics. Proposition~\ref{prop:hard_budget} already guarantees
    \begin{align} 
        \sum_{t=0}^{T-1} c_{i,t} \le \lfloor B_CT\rfloor
    \end{align} 
    for every sensor and every realized trajectory. Consequently, communication feasibility does not require a Lagrange multiplier. The implementation nevertheless includes an auxiliary nonnegative communication price $\lambda_C$ that discourages persistent operation near the available transmission inventory.

    The reward used internally for policy and value updates is
    \begin{align}
    \label{eq:lag_reward} 
        \tilde r_t = r_t - \lambda_E E_t - \lambda_C\bar c_t. 
    \end{align} 
    The canonical environment reward $r_t$, rather than $\tilde r_t$, is used when reporting episode return in Section~\ref{sec:experiments}. Thus, $\tilde r_t$ is a training signal and does not redefine the reported systems objective.

    For a rollout containing $H$ environment transitions, define
    \begin{align}
    \label{eq:rollout_energy_rollout_comm}
        \bar E = \frac{1}{H} \sum_{t=1}^{H} E_t, \quad
        \bar C = \frac{1}{H} \sum_{t=1}^{H} \bar c_t.
    \end{align} 
    The multipliers are updated by projected dual ascent, 
    \begin{align} 
        \lambda_E &\leftarrow \clip_{[0,\lambda_{\max}]} \left( \lambda_E + \eta_\lambda \left[ \bar E-B_E \right] \right), \label{eq:dual_energy}\\ 
        \lambda_C &\leftarrow \clip_{[0,\lambda_{\max}]} \left( \lambda_C + \eta_\lambda \left[ \bar C-B_C \right] \right), \label{eq:dual_comm} 
    \end{align} 
    with $\eta_\lambda = 0.08, \lambda_{\max} = 20$. 

    When rollout-average resource use exceeds the corresponding target, its adaptive price increases; when utilization remains below the target, the price decreases toward zero. The two prices should nevertheless be interpreted differently. The energy price is associated with the expected energy target in \eqref{eq:training_energy_constraint}, whereas $\lambda_C$ is an auxiliary utilization regularizer because pathwise communication feasibility is already guaranteed by the token dynamics.

    Because PPO below uses a discounted return with $\gamma<1$, while \eqref{eq:training_energy_constraint} and \eqref{eq:dual_energy} use finite-horizon average resource statistics, this implementation is best viewed as an adaptive primal--dual-style resource pricing scheme rather than an exact saddle-point solver for the undiscounted average-cost constrained problem. The empirical activity of the resource prices and the resulting budget utilization are therefore important diagnostics of the operating point.

\subsection{Centralized Value Estimation and GAE}
\label{subsec:gae}
    The centralized critic uses the unordered observation set $O_t$ defined in Section~\ref{subsec:critic} and estimates return under the training reward $\tilde r_t$. For transition $t$, temporal-difference residual is
    \begin{align}
    \label{eq:td_residual} 
        \delta_t = \tilde r_t + \gamma (1-d_t) V_{\psi_{\mathrm{old}}} \left( O_{t+1} \right) - V_{\psi_{\mathrm{old}}} \left( O_t \right), 
    \end{align} 
    where $ d_t\in\{0,1\}$ indicates episode termination.
    Generalized advantage estimation (GAE) \cite{schulman2016gae} recursively forms 
    \begin{align}
    \label{eq:gae} 
        \hat A_t = \delta_t + \gamma \lambda_{\mathrm{GAE}} (1-d_t) \hat A_{t+1}, 
    \end{align} 
    with $\gamma = 0.97, \lambda_{\mathrm{GAE}} = 0.95$. The parameter $\lambda_{\mathrm{GAE}}$ controls the usual bias--variance tradeoff: smaller values rely more heavily on one-step critic predictions, whereas values close to one propagate longer-horizon reward information.

    Because all sensors share the same team reward, the same team-level advantage $\hat A_t$ is associated with the agents acting at time $t$. Their policy updates remain agent specific because each contribution contains a different observation, requested action, and policy likelihood ratio.

    The corresponding bootstrapped return target is 
    \begin{align}
    \label{eq:value_target} 
        \hat R_t = \hat A_t + V_{\psi_{\mathrm{old}}} \left( O_t \right). 
    \end{align} 
    The centralized critic minimizes 
    \begin{align}
    \label{eq:critic_loss} 
        \mathcal{L}_V(\psi) = \frac{1}{2} \E_t \left[ \left( V_\psi(O_t) - \hat R_t \right)^2 \right]. 
    \end{align}

\subsection{Factored Multi-Agent PPO Objective}
\label{subsec:ppo_objective}
    HQ-MAPPO uses the clipped PPO objective \cite{schulman2017ppo,yu2022mappo}. The policy acts on the requested factored action 
    $a_{i,t}^{\mathrm{req}} = \big( u_{i,t}, c_{i,t}^{\mathrm{req}} \big)$. Using the factorization in \eqref{eq:factor_policy}, the likelihood ratio is
    \begin{align}
    \label{eq:ppo_ratio} 
        \!\!\rho_{i,t}(\theta) \!=\! \exp\! \left[ \log \!\pi_\theta \left( a_{i,t}^{\mathrm{req}} \!\mid\! o_{i,t} \right) \!-\! \log \!\pi_{\theta_{\mathrm{old}}} \left( a_{i,t}^{\mathrm{req}} \!\mid\! o_{i,t} \right) \right]. \!
    \end{align} 
    The distinction between requested and executed communication is important. PPO evaluates the probability of $c_{i,t}^{\mathrm{req}}$, because that is the action sampled from the policy. The physical execution layer subsequently maps the request to $c_{i,t}^{\mathrm{exec}}$ according to the energy and token states. Blocked requests therefore affect learning through the resulting environment transition, resource state, and reward, but they are not retroactively relabelled as different policy actions.

    The clipped actor objective is
    \begin{align}
    \label{eq:ppo_clip_loss} 
        \mathcal{L}_{\clip}(\theta) \!=\! - \E_{i,t} 
        & \Big[ \min \Big( \rho_{i,t}(\theta)\hat A_t, \\ 
        &\quad \clip \big( \rho_{i,t}(\theta), 1 \!-\!\epsilon, 1\!+\!\epsilon \big) \hat A_t \Big) \Big], \nonumber
    \end{align} 
    where $\epsilon = 0.20$. The factorized policy entropy is 
    \begin{align}
    \label{eq:factor_entropy} 
        \mathcal{H}_{i,t} = \mathcal{H} \left( \pi_\theta^S( \cdot\mid o_{i,t}) \right) + \mathcal{H} \left( \pi_\theta^C( \cdot\mid o_{i,t}) \right). 
    \end{align} 
    The complete actor loss becomes 
    \begin{align}
    \label{eq:ppo} 
        \mathcal{L}_{\mathrm{actor}}(\theta) = \mathcal{L}_{\clip}(\theta) - \beta_H \E_{i,t} \left[ \mathcal{H}_{i,t} \right], 
    \end{align} 
    with $\beta_H = 0.010$.
    The entropy term prevents premature collapse of either action head during early training. Because the sensing and communication heads share the classical--quantum representation, gradients from both objectives propagate through the post-processing network, variational feature map, and classical encoder. The entire actor is therefore optimized end-to-end.

\subsection{Hard Feasibility vs. Learned Resource Adaptation}
\label{subsec:hard_soft_training}
    It is useful to distinguish three resource mechanisms appearing in the training procedure. First, the canonical team reward already penalizes $E_t$ and $\bar c_t$, which encourages economical behavior even inside the feasible region. Second, the dual variables impose adaptive shadow prices. Their strength changes according to observed resource utilization and therefore makes the tradeoff responsive to the current training regime. Third, the communication-token dynamics impose an execution-level constraint that cannot be violated regardless of the learned policy. 
    The resulting hierarchy is 
    \begin{align}
    \label{eq:resource_hierarchy} 
        \!\!\underbrace{ \text{reward penalties} }_{\text{efficiency preference}} +\!\!\!\! \underbrace{ \text{dual prices} }_{\text{adaptive resource pressure}} \!\!\!\!\!+ \underbrace{ \text{token filter} }_{\text{pathwise feasibility}}. 
    \end{align} 
    These mechanisms are intentionally not interchangeable. In particular, neither the fixed reward coefficient nor an adaptive price can provide the trajectory-wise communication guarantee of Proposition~\ref{prop:hard_budget}. Conversely, the hard token filter guarantees feasibility but does not by itself teach the actor to avoid wasteful or repeatedly blocked requests.

\subsection{Validation and Checkpoint Selection}
\label{subsec:checkpoint_selection}
    Training performance alone is not used to select the reported policy. At fixed intervals, candidate checkpoints are evaluated on a held-out validation seed bank under nominal and in-distribution stress conditions. The validation environments are fixed across architectures so that checkpoint selection is based on the same operating conditions for every model. 
    
    The BC-only checkpoint is retained as a separate reference, while MAPPO checkpoints are evaluated for task performance and resource behavior. The final model is selected from the validation bank before evaluation on the held-out nominal, stress, and network-size test conditions reported in Section~\ref{sec:experiments}. Test episodes therefore do not participate in checkpoint selection.

    Algorithm~\ref{alg:hqmappo} summarizes the complete procedure.

    \begin{algorithm}[h]
    \caption{Constrained HQ-MAPPO Training}
    \label{alg:hqmappo}
    \begin{algorithmic}[1]
    \Require Training simulator, shared actor $\pi_\theta$, centralized critic $V_\psi$, budgets $B_E,B_C$ 
    \State Collect mixed greedy/random demonstrations 
    \State Warm-start $\pi_\theta$ using class-balanced behavior cloning 
    \State Save the BC-only checkpoint 
    \State Initialize $\lambda_E,\lambda_C\ge0$ 
    \For{PPO update $k=1,\ldots,K_{\mathrm{upd}}$}
        \State Initialize rollout buffer
        \While{fewer than $H$ environment transitions have been collected}
            \If{a new episode begins}
                \State Sample source initialization and randomized cyber-physical stress $\xi$
                \State Reset energy, communication tokens, local and receiver caches, and tracker state
            \EndIf
            \For{sensor $i=1,\ldots,N$}
                \State Construct decentralized observation $o_{i,t}$
                \State Sample $u_{i,t}\sim \pi_\theta^S(\cdot\mid o_{i,t})$, $c_{i,t}^{\mathrm{req}}\sim \pi_\theta^C(\cdot\mid o_{i,t})$
            \EndFor
            \State Apply sensing actions and update local measurement caches 
            \State Apply energy/token feasibility to obtain executed transmissions 
            \State Simulate edge availability and packet delivery 
            \State Update receiver-side caches, the communication-conditioned network-level tracker
            \State Compute canonical reward $r_t$ 
            \State Form training reward $\tilde r_t$ using \eqref{eq:lag_reward} 
            \State Store observations, requested actions, old log-probabilities, resource statistics, $\tilde r_t$, termination flag, and value estimate
        \EndWhile
        \State Compute team GAE using \eqref{eq:gae}
        \State Form critic targets using \eqref{eq:value_target}
        \For{PPO epoch $e=1,\ldots,E_{\mathrm{PPO}}$}
            \State Update actor, critic using \eqref{eq:ppo}, \eqref{eq:critic_loss}
        \EndFor
        \State Update $\lambda_E$ and $\lambda_C$ using
        \eqref{eq:dual_energy}--\eqref{eq:dual_comm}
        \If{$k$ is a validation checkpoint}
            \State Evaluate the fixed nominal and ID-stress validation bank
            \State Record task performance and resource-feasibility statistics
            \State Save the candidate if validation criterion improves
        \EndIf
    \EndFor
    \State Select the validation-best feasible checkpoint
    \State Evaluate only the selected checkpoint on held-out test conditions
    \end{algorithmic}
    \end{algorithm}

\section{Experimental Evaluation}
\label{sec:experiments}
\label{sec:evaluation}
    This section evaluates HQ-MAPPO from three complementary perspectives. First, we examine end-to-end sensing performance through physical tracking accuracy, source coverage, communication, energy use, and zero-shot transfer to a larger sensor team. Second, we isolate the representation comparison using the exact separable surrogate and structured classical controls developed in Section~\ref{sec:mechanism}. Third, we examine behavior-cloning fine-tuning, hard communication feasibility, tracker confidence, and classical-software cost to identify both the useful operating regime and the limitations of the proposed architecture.

\subsection{Evaluation Protocol and Statistical Methodology}
\label{subsec:eval_protocol}
\noindent \textbf{Training and evaluation configuration.}
    All learned policies are trained with $N_{\mathrm{train}}=12$ stationary sensors and $K=3$ moving sources. The same trained actor is then evaluated both at the training network size and, without retraining or parameter modification, on a network containing $ N_{\mathrm{test}}=24$ sensors. The $12\!\rightarrow\!24$ experiment therefore evaluates whether the fixed-dimensional decentralized actor and permutation-invariant CTDE construction developed in Sections~\ref{sec:observation} and~\ref{sec:architecture} are useful beyond the exact team size encountered during optimization.

    The principal configuration is summarized in Table~\ref{tab:trainconfig}. Optimization details such as the PPO objective, GAE parameters, behavior-cloning procedure, and dual updates are given in Section~\ref{sec:training} and are not repeated here.

    \begin{table}[h]
    \caption{Principal training and evaluation configuration.}
    \label{tab:trainconfig}
    \centering
    \begin{tabular}{ll}
    \toprule
        \textbf{Parameter} & \textbf{Value}\\
    \midrule
        Training sensors $N_{\mathrm{train}}$ & 12\\
        Evaluation sensors $N_{\mathrm{test}}$ & 12, 24\\
        Moving sources $K$ & 3\\
        Episode horizon $T$ & 56\\
        Physical graph & 3-nearest-neighbor\\
        Independent training seeds & 3 ($0,1,2$)\\
        Held-out episodes & 12 / seed / condition\\
        MAPPO updates & 50\\
        Rollout transitions / update & 160\\
        Validation interval & every 5 updates\\
        Validation regimes & nominal, ID stress\\
        Energy budget $B_E$ & 0.028\\
        Communication budget $B_C$ & 0.18\\
        Quantum latent dimension & 6 qubits\\
        Variational depth & 2\\
        Readout dimension & $6Z+6ZZ$\\
    \bottomrule
    \end{tabular}
    \end{table}
    
    The values $B_E=0.028, B_C=0.18$ define the principal resource operating point studied here; they should not be interpreted as universally optimal budgets. In particular, $B_C=0.18$ together with $T=56$ gives exactly ten available transmission tokens per sensor, as established in Section~\ref{sec:system}.

\vspace{0.2cm}
\noindent \textbf{Training distribution and evaluation regimes.}
    Training uses continuous domain randomization over $\sigma_n \in [0.06,0.18]$, $p_f \in [0,0.22]$, $p_s \in [0,0.18]$, $p_{\mathrm{loss}} \in [0,0.25]$, $v \in [0.045,0.090]$, $e_0 \in [0.38,0.55]$, $p_{\mathrm{edge}} \in [0,0.10]$.
    We evaluate three fixed operating regimes listed in Table~\ref{tab:stress}. The nominal condition represents a low-stress operating point. The ID-stress condition deliberately combines disturbances near the high-stress boundary of the training support. The severe OOD condition moves every listed disturbance beyond its corresponding training range and therefore tests extrapolation rather than interpolation.

    \begin{table*}[h] 
    \caption{Evaluation regimes. ID stress remains within the training support but simultaneously approaches its difficult boundary, the severe OOD point lies outside the training support in every listed disturbance dimension.}
    \label{tab:stress} 
    \centering 
    \begin{tabular}{lccccccc} 
    \toprule 
        \textbf{Scenario} & \textbf{Noise std.} & \textbf{Failure} & \textbf{Spoofing} & \textbf{Packet loss} & \textbf{Source speed} & \textbf{Initial energy} & \textbf{Edge dropout} \\ 
    \midrule 
        Nominal & 0.08 & 0.00 & 0.00 & 0.02 & 0.055 & 0.50 & 0.00 \\ 
        ID stress & 0.18 & 0.22 & 0.18 & 0.25 & 0.085 & 0.42 & 0.10 \\ 
        Severe OOD & 0.24 & 0.32 & 0.28 & 0.40 & 0.105 & 0.36 & 0.18 \\ 
    \bottomrule 
    \end{tabular} 
    \end{table*}
    The severe OOD regime is intentionally aggressive. It is not intended to represent a slightly perturbed validation condition; rather, it asks whether policies optimized under the randomized training envelope continue to behave sensibly when several cyber-physical disturbances simultaneously exceed that envelope.

\vspace{0.2cm}
\noindent \textbf{Baselines and representation controls.}
    We compare HQ-RZZ against both hand-designed policies and learned architectures trained under the same environment and evaluation protocol. 
    \begin{itemize}[leftmargin=*] 
        \item \textbf{Greedy} is a hand-designed threshold controller using local preview strength, energy, health, uncertainty, and communication state. 
        \item \textbf{Diversity Greedy} augments the basic heuristic with information-diversity cues derived from local novelty and disagreement with received neighbor information. 
        \item \textbf{Classical MAPPO} uses a conventional MLP actor with a closely matched total actor size and the same CTDE training, communication model, reward, and checkpoint-selection procedure. 
        \item \textbf{Classical Trigonometric} uses the structured periodic map in Section~\ref{subsec:trig_control}, retaining the same encoder, post-processing network, and policy heads. 
        \item \textbf{Analytic Product} is the exact classical Bloch-vector realization of the separable circuit from Proposition~\ref{prop:product}. 
        \item \textbf{HQ No-Entanglement} evaluates the same separable feature class using statevector simulation. 
        \item \textbf{HQ-RZZ} is the entangling hybrid actor with the active nonterminal ring interaction described in Sections~\ref{subsec:vqc} and~\ref{subsec:rzz_mechanism}. 
    \end{itemize} 
    The analytic product model is the preferred separable mechanism control: under identical parameters, it implements the same noiseless actor mapping as the no-entanglement statevector model. The trigonometric model asks whether generic periodic nonlinear structure explains the result. Neither comparison, however, replaces the stronger interaction-matched classical pairwise control defined by the claim hierarchy in Section~\ref{subsec:mechanism_hierarchy}.
    
\noindent \textbf{Independent statistical unit.}
    The experimental unit is the \emph{training seed}, not an individual evaluation episode. For model $m$, scenario $c$, network size $N$, and training seed $s$, let \begin{align}\label{eq:within_seed_average} \overline X_{m,c,N,s} = \frac{1}{M} \sum_{e=1}^{M} X_{m,c,N,s,e}, \quad M=12, \end{align} denote the episode-averaged metric for that independently trained policy.
    With $S=3$ training seeds, we report 
    \begin{align}
    \label{eq:across_seed_mean} 
        \overline X_{m,c,N} = \frac{1}{S} \sum_{s=1}^{S} \overline X_{m,c,N,s}, 
    \end{align} 
    together with the sample standard deviation 
    \begin{align}
    \label{eq:across_seed_std} 
        s_X = \sqrt{ \frac{1}{S-1} \sum_{s=1}^{S} \left( \overline X_{m,c,N,s} - \overline X_{m,c,N} \right)^2 }. 
    \end{align} 
    Accordingly, all reported $\mathrm{mean}\pm\mathrm{standard\ deviation}$ values describe variation across independently trained policies after within-seed episode averaging. We do not treat the $3\times12=36$ evaluation episodes as 36 independent training replicates. Since only three training seeds are available, the analysis emphasizes effect magnitude, paired seed direction, and consistency across operating conditions rather than asymptotic significance claims.

\noindent \textbf{Implementation.}
    The experiments use PyTorch with differentiable complex statevector operations on an NVIDIA GeForce RTX~2080~Ti. All quantum timing reported below is therefore classical-GPU statevector simulation time. The timing results measure implementation cost of the simulated representation and should not be interpreted as physical quantum-device latency.

\subsection{Primary Tracking, Resource, and Zero-Shot Scaling}
\label{subsec:primary_results}
    The $N\!=\!24$ experiment is the primary systems result because the actor is trained only with $N\!=\!12$ sensors. Table~\ref{tab:n24} reports tracking performance and resource use. This joint view is important: a policy that obtains low tracking error only by sensing or communicating aggressively is not necessarily preferable in a resource-constrained sensor network.

    \begin{table*}[h] 
    \caption{Zero-shot evaluation at $N\!=\!24$. Policies are trained only with $N\!=\!12$. Values are mean $\pm$ standard deviation across three independent training seeds. Lower RMSE, miss rate, energy, and communication are preferable when task performance is comparable.} 
    \label{tab:n24} 
    \centering 
    \setlength{\tabcolsep}{3.0pt} 
    \begin{tabular}{llrrrrrr} 
    \toprule 
        \textbf{Scenario} & \textbf{Model} & \textbf{Return} & \textbf{RMSE} & \textbf{Miss Rate} & \textbf{Coverage} & \textbf{Energy} & \textbf{Comm.} \\ 
    \midrule 
        \multirow{7}{*}{Nominal} & Greedy & $14.58\pm1.90$ & $0.318\pm0.012$ & $0.545\pm0.013$ & $0.319\pm0.012$ & $0.0081\pm0.0000$ & $0.166\pm0.001$ \\ 
        & Diversity Greedy & $2.37\pm2.63$ & $0.348\pm0.016$ & $0.604\pm0.028$ & $0.237\pm0.005$ & $0.0090\pm0.0000$ & $0.166\pm0.001$ \\ 
        & Classical MAPPO & $11.81\pm13.40$ & $0.308\pm0.039$ & $0.505\pm0.081$ & $0.159\pm0.017$ & $0.0048\pm0.0007$ & $0.123\pm0.028$ \\ 
        & Classical Trig. & $19.35\pm11.01$ & $0.290\pm0.025$ & $0.489\pm0.061$ & $0.242\pm0.024$ & $0.0058\pm0.0008$ & $0.115\pm0.002$ \\ 
        & Analytic Product & $13.49\pm5.77$ & $0.296\pm0.016$ & $0.505\pm0.037$ & $0.199\pm0.016$ & $0.0053\pm0.0008$ & $0.129\pm0.029$ \\ 
        & HQ No-Ent. & $12.08\pm4.25$ & $0.306\pm0.007$ & $0.515\pm0.035$ & $0.184\pm0.012$ & $0.0052\pm0.0008$ & $0.137\pm0.032$ \\ 
        & \textbf{HQ-RZZ} & $\mathbf{23.22\pm4.68}$ & $\mathbf{0.284\pm0.013}$ & $\mathbf{0.468\pm0.021}$ & $0.220\pm0.005$ & $0.0048\pm0.0005$ & $0.123\pm0.011$ \\ 
    \midrule 
        \multirow{7}{*}{ID stress} & Greedy & $-21.64\pm5.06$ & $0.401\pm0.023$ & $0.716\pm0.033$ & $0.145\pm0.002$ & $0.0059\pm0.0001$ & $0.095\pm0.002$ \\ 
        & Diversity Greedy & $-27.71\pm5.36$ & $0.400\pm0.026$ & $0.747\pm0.026$ & $0.120\pm0.005$ & $0.0060\pm0.0001$ & $0.114\pm0.001$ \\ 
        & Classical MAPPO & $-29.93\pm9.42$ & $0.413\pm0.037$ & $0.740\pm0.049$ & $0.093\pm0.002$ & $0.0054\pm0.0005$ & $0.130\pm0.021$ \\ 
        & Classical Trig. & $-27.12\pm7.25$ & $\mathbf{0.383\pm0.021}$ & $0.703\pm0.016$ & $0.128\pm0.006$ & $0.0058\pm0.0003$ & $0.113\pm0.009$ \\ 
        & Analytic Product & $-30.76\pm9.81$ & $0.413\pm0.013$ & $0.736\pm0.012$ & $0.107\pm0.004$ & $0.0054\pm0.0007$ & $0.121\pm0.019$ \\ 
        & HQ No-Ent. & $-29.25\pm5.41$ & $0.414\pm0.026$ & $0.731\pm0.037$ & $0.107\pm0.003$ & $0.0055\pm0.0005$ & $0.128\pm0.025$ \\
        & \textbf{HQ-RZZ} & $\mathbf{-21.39\pm3.03}$ & $0.384\pm0.022$ & $\mathbf{0.698\pm0.008}$ & $0.121\pm0.001$ & $0.0054\pm0.0001$ & $0.125\pm0.010$ \\ 
    \midrule 
        \multirow{7}{*}{Severe OOD} & \textbf{Greedy} & $\mathbf{-28.34\pm3.20}$ & $\mathbf{0.393\pm0.013}$ & $0.768\pm0.020$ & $\mathbf{0.099\pm0.002}$ & $0.0046\pm0.0002$ & $0.073\pm0.002$ \\ 
        & Diversity Greedy & $-29.88\pm0.77$ & $0.396\pm0.010$ & $\mathbf{0.761\pm0.009}$ & $0.089\pm0.004$ & $0.0046\pm0.0002$ & $0.079\pm0.002$ \\ 
        & Classical MAPPO & $-47.93\pm4.02$ & $0.434\pm0.025$ & $0.797\pm0.024$ & $0.069\pm0.007$ & $0.0051\pm0.0003$ & $0.122\pm0.021$ \\ 
        & Classical Trig. & $-48.76\pm2.39$ & $0.415\pm0.018$ & $0.768\pm0.007$ & $0.085\pm0.004$ & $0.0052\pm0.0003$ & $0.094\pm0.013$ \\ 
        & Analytic Product & $-45.45\pm11.55$ & $0.421\pm0.011$ & $0.769\pm0.016$ & $0.076\pm0.006$ & $0.0050\pm0.0005$ & $0.104\pm0.014$ \\
        & HQ No-Ent. & $-49.58\pm11.79$ & $0.430\pm0.023$ & $0.777\pm0.018$ & $0.075\pm0.007$ & $0.0050\pm0.0005$ & $0.112\pm0.023$ \\ 
        & HQ-RZZ & $-45.30\pm2.83$ & $0.417\pm0.012$ & $0.770\pm0.010$ & $0.083\pm0.004$ & $0.0049\pm0.0002$ & $0.111\pm0.010$ \\ 
    \bottomrule 
    \end{tabular} 
    \end{table*}

\vspace{0.2cm}
\noindent \textbf{Nominal zero-shot transfer.}
    HQ-RZZ obtains the largest mean return, $23.22\pm4.68$ and the lowest tracking RMSE, $0.284\pm0.013$ despite never being trained with 24 sensors. Relative to the exact analytic product-state surrogate, the return improves by $\Delta J = 23.22-13.49 = 9.73$ while mean RMSE decreases from $0.296$ to $0.284$, corresponding to an approximately $4.1\%$ reduction.

    The systems comparison with Greedy is also informative. Greedy achieves the largest raw source coverage, $0.319$ since it senses and communicates aggressively. HQ-RZZ instead obtains lower tracking error while using substantially less energy and communication with $E$ from $0.0081$ to $0.0048$ and $\bar c$ from $0.166$ to $0.123$. Thus, the learned policy is not simply maximizing physical coverage; it is learning a different sensing--communication tradeoff that produces better tracking with fewer resources.

\vspace{0.2cm}
\noindent \textbf{In-distribution stress.}
    Under the simultaneous presence of measurement noise, $22\%$ sensor failure, $18\%$ spoofing, $25\%$ packet loss, reduced initial energy, and $10\%$ edge dropout, HQ-RZZ obtains $-21.39\pm3.03$ return compared with $-30.76\pm9.81$ for the exact product-state surrogate. The corresponding RMSE decreases from $0.413\pm0.013$ to $ 0.384\pm0.022$ an approximately $7\%$ reduction in the mean localization error.

    The classical trigonometric actor reaches a nearly identical mean RMSE, $0.383\pm0.021$ while achieving a lower mean return than HQ-RZZ. This distinction is important. The advantage observed for HQ-RZZ is not a uniform domination of every localization metric; rather, it is strongest in the joint tracking--resource objective captured by the episode return. The strong performance of the trigonometric control also reinforces the need for structured classical baselines when interpreting the quantum representation.

\vspace{0.2cm}
\noindent \textbf{Severe distribution shift.}
    The ranking changes substantially when all principal disturbances move outside the training support. Greedy obtains $-28.34\pm3.20$ return and $ 0.393\pm0.013$ RMSE, whereas HQ-RZZ reaches only $-45.30\pm2.83$ and $0.417\pm0.012$, respectively. The severe OOD result therefore identifies a genuine robustness boundary: the learned representation improves coordination within and near its training envelope, but the hand-designed local rule extrapolates more conservatively when the environment changes beyond that envelope. We do not interpret the nominal/ID advantage as evidence of universal robustness.

    \begin{figure}[h!]
     \subfigure[]{
        \includegraphics[width=0.22\textwidth,height=0.125\textheight]{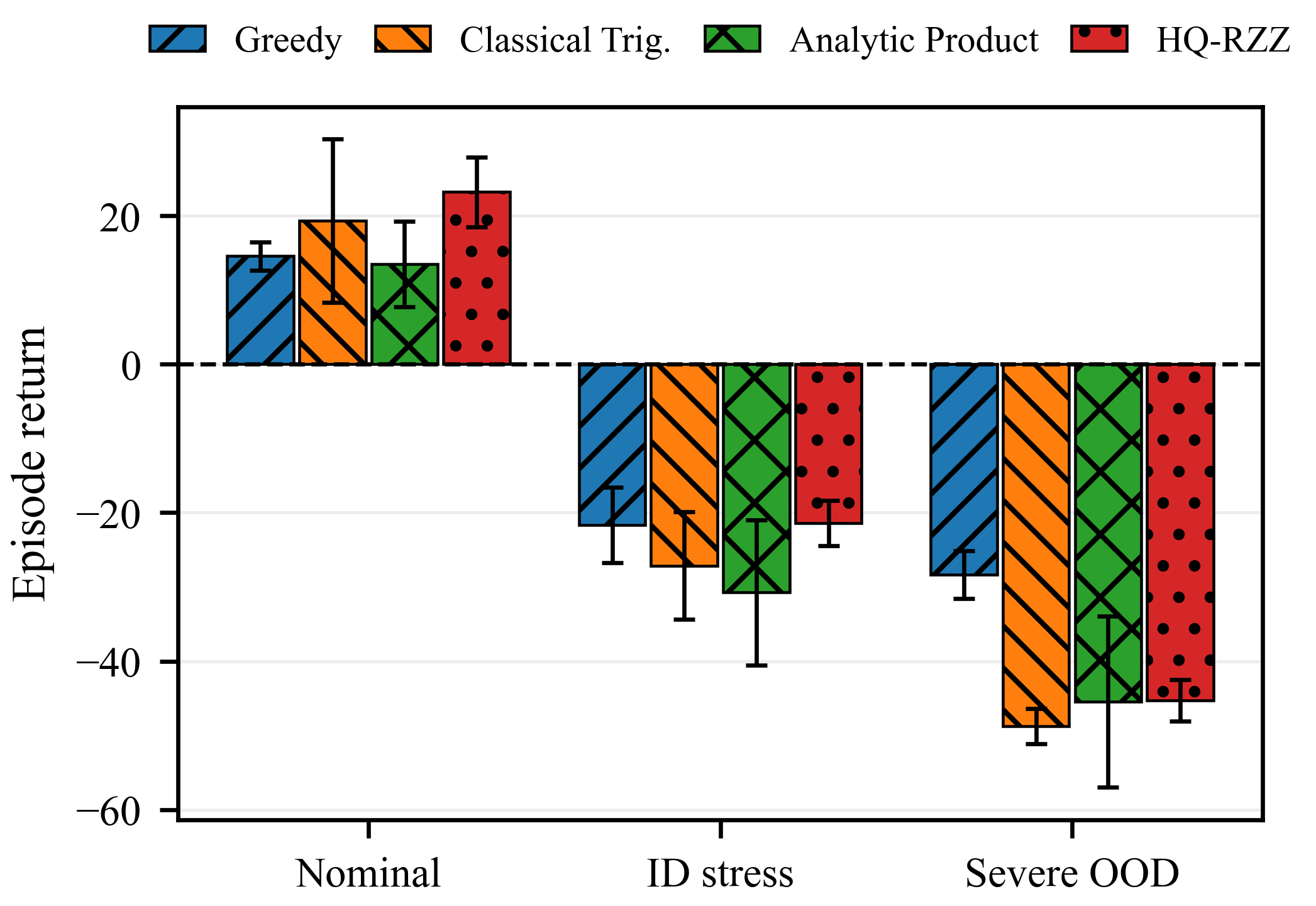}
	    \label{fig:a_zero_shot_N24_episode_return} 
        }
	\hspace*{-.05in}
    \subfigure[]{
        \includegraphics[width=0.22\textwidth,height=0.125\textheight]{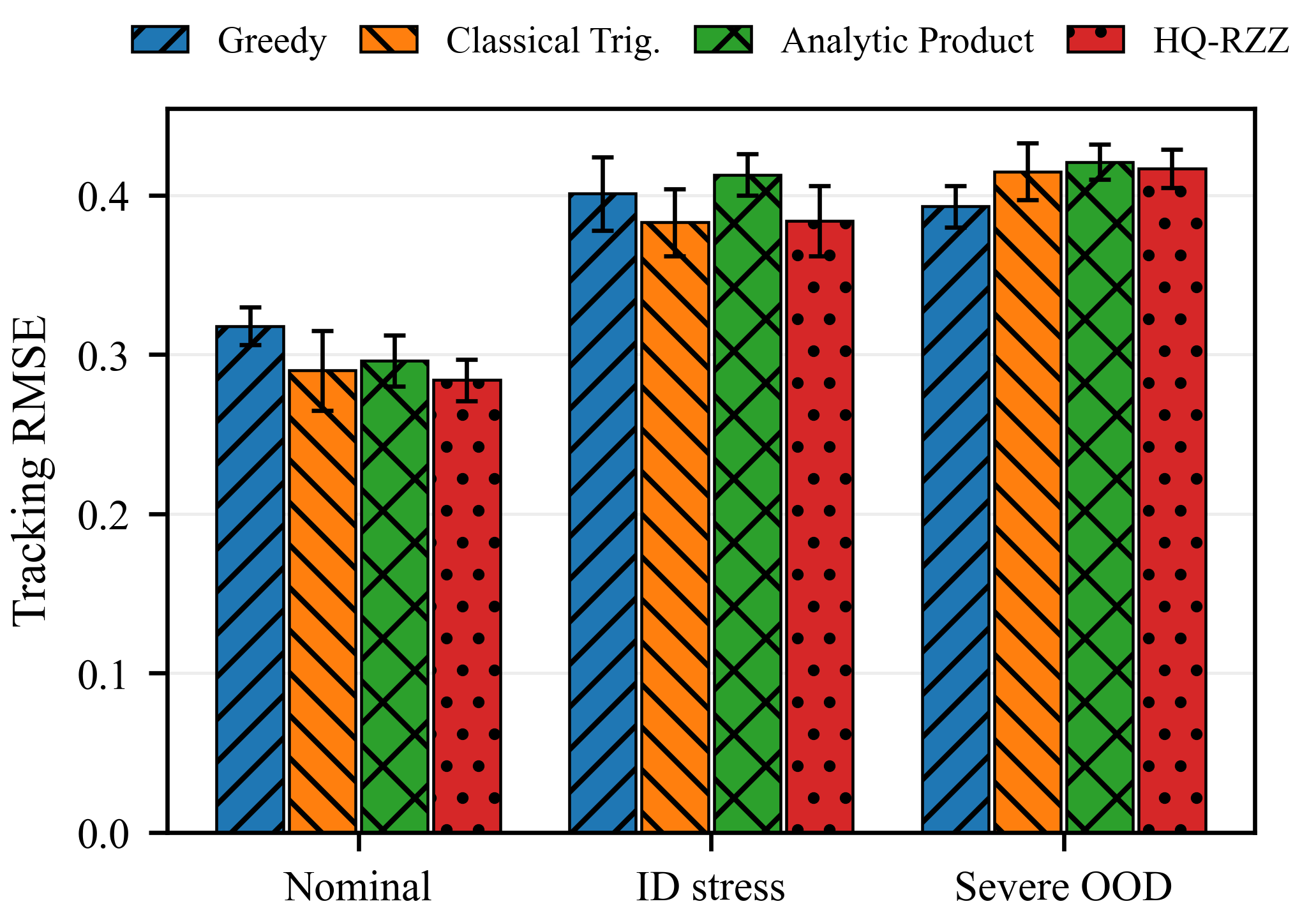}
        \label{fig:b_zero_shot_N24_tracking_RMSE}
        }
    \vspace{-0.2cm}
	\caption{Zero-shot performance at $N\!=\!24$ after training exclusively with $N\!=\!12$ sensors. (a) Episode return and (b) physical tracking RMSE under nominal, in-distribution (ID), and severe out-of-distribution (OOD) conditions.}
    \label{fig:n24_primary}
    \end{figure}

\vspace{0.2cm}
\noindent \textbf{Performance at the training network size.} 
    To determine whether the interaction pattern is unique to the zero-shot experiment, Table~\ref{tab:n12} compares the learned representations at the training team size.

    \begin{table*}[h] 
    \caption{Learned-policy evaluation at the training network size $N=12$. Values are mean $\pm$ standard deviation across independent training seeds.} 
    \label{tab:n12} 
    \centering 
    \setlength{\tabcolsep}{3.2pt} 
    \begin{tabular}{llrrrr} 
    \toprule 
        \textbf{Scenario} & \textbf{Model} & \textbf{Return} & \textbf{RMSE} & \textbf{Miss Rate} & \textbf{Comm.} \\ 
    \midrule 
        \multirow{5}{*}{Nominal} & Classical MAPPO & $-18.37\pm7.60$ & $0.399\pm0.032$ & $0.660\pm0.036$ & $0.118\pm0.027$ \\ 
        & Classical Trig. & $-13.00\pm8.74$ & $0.367\pm0.029$ & $0.649\pm0.042$ & $0.105\pm0.002$ \\ 
        & Analytic Product & $-13.67\pm2.52$ & $0.374\pm0.018$ & $0.633\pm0.031$ & $0.123\pm0.029$ \\ 
        & HQ No-Ent. & $-14.46\pm1.74$ & $0.375\pm0.009$ & $0.644\pm0.023$ & $0.130\pm0.033$ \\ 
        & \textbf{HQ-RZZ} & $\mathbf{-10.30\pm2.25}$ & $\mathbf{0.361\pm0.020}$ & $\mathbf{0.633\pm0.010}$ & $0.112\pm0.011$ \\ 
    \midrule 
        \multirow{5}{*}{ID stress} & Classical MAPPO & $-39.82\pm6.79$ & $0.450\pm0.038$ & $0.804\pm0.031$ & $0.130\pm0.023$ \\ 
        & Classical Trig. & $-40.54\pm8.26$ & $0.433\pm0.022$ & $0.791\pm0.024$ & $0.112\pm0.011$ \\ 
        & Analytic Product & $-40.64\pm7.52$ & $0.450\pm0.024$ & $0.800\pm0.016$ & $0.122\pm0.021$ \\ 
        & HQ No-Ent. & $-40.73\pm4.05$ & $0.452\pm0.022$ & $0.799\pm0.010$ & $0.130\pm0.025$ \\ 
        & \textbf{HQ-RZZ} & $\mathbf{-32.69\pm3.70}$ & $\mathbf{0.423\pm0.017}$ & $\mathbf{0.766\pm0.021}$ & $0.126\pm0.009$ \\ 
    \midrule 
        \multirow{5}{*}{Severe OOD} & Classical MAPPO & $-54.43\pm6.22$ & $0.465\pm0.016$ & $0.825\pm0.015$ & $0.124\pm0.024$ \\ 
        & Classical Trig. & $-59.64\pm2.86$ & $0.459\pm0.014$ & $0.825\pm0.004$ & $0.097\pm0.014$ \\ 
        & Analytic Product & $-57.18\pm10.67$ & $0.476\pm0.012$ & $0.833\pm0.012$ & $0.106\pm0.011$ \\ 
        & HQ No-Ent. & $-56.99\pm5.52$ & $0.458\pm0.037$ & $0.825\pm0.022$ & $0.115\pm0.022$ \\ 
        & HQ-RZZ & $-55.63\pm2.88$ & $0.450\pm0.024$ & $0.818\pm0.009$ & $0.114\pm0.015$ \\
    \bottomrule 
    \end{tabular} 
    \end{table*}
    
    The training-size results reproduce the principal nominal/ID mechanism pattern. Relative to the analytic product surrogate, HQ-RZZ increases mean return from $-13.67 \quad\text{to}\quad -10.30$ nominally and from $-40.64 \quad\text{to}\quad -32.69$ under ID stress. Thus, the $N=24$ result is not created solely by the change in network size. Severe OOD performance, however, remains unstable relative to the controlled baselines.

\subsection{Controlled Representation Analysis}
\label{subsec:representation_results}
    The aggregate tables answer the systems question, but the representation claim is better examined through paired differences between independently trained HQ-RZZ and exact analytic-product policies. For training seed $s$, define the paired return difference 
    \begin{align}
    \label{eq:paired_return_gap} 
        \Delta J_s = J_{\mathrm{RZZ},s} - J_{\mathrm{Product},s}, 
    \end{align} 
    and the tracking improvement 
    \begin{align}
    \label{eq:paired_rmse_gap} 
        \Delta_{\mathrm{RMSE},s} = \mathrm{RMSE}_{\mathrm{Product},s} - \mathrm{RMSE}_{\mathrm{RZZ},s}. 
    \end{align} 
    With these definitions, positive values favor HQ-RZZ.

    \begin{table*}[h] 
    \caption{Per-training-seed HQ-RZZ difference relative to the exact analytic product-state surrogate. Positive values favor HQ-RZZ. These paired differences are descriptive because only three independent training seeds are available.} 
    \label{tab:seedgap} 
    \centering 
    \setlength{\tabcolsep}{4pt} 
    \begin{tabular}{cclrrrrl} 
    \toprule 
        $N$ & \textbf{Scenario} & \textbf{Metric} & \textbf{Seed 0} & \textbf{Seed 1} & \textbf{Seed 2} & \textbf{Positive} & \textbf{Interpretation} \\ 
    \midrule 
        12 & Nominal & $\Delta J$ & $+3.268$ & $+4.517$ & $+2.307$ & $3/3$ & Consistent \\ 
        12 & Nominal & $\Delta_{\mathrm{RMSE}}$ & $+0.0023$ & $+0.0257$ & $+0.0089$ & $3/3$ & Consistent \\ 
        12 & ID stress & $\Delta J$ & $+2.732$ & $+7.730$ & $+13.372$ & $3/3$ & Consistent \\ 
        12 & ID stress & $\Delta_{\mathrm{RMSE}}$ & $+0.0126$ & $+0.0358$ & $+0.0325$ & $3/3$ & Consistent \\ 
        12 & Severe OOD & $\Delta J$ & $-5.131$ & $-1.969$ & $+11.754$ & $1/3$ & Inconsistent \\
    \midrule 
        24 & Nominal & $\Delta J$ & $+10.110$ & $+6.131$ & $+12.954$ & $3/3$ & Consistent \\ 
        24 & Nominal & $\Delta_{\mathrm{RMSE}}$ & $+0.0137$ & $+0.0020$ & $+0.0203$ & $3/3$ & Consistent \\ 
        24 & ID stress & $\Delta J$ & $+0.703$ & $+5.566$ & $+21.863$ & $3/3$ & Consistent \\ 
        24 & ID stress & $\Delta_{\mathrm{RMSE}}$ & $+0.0126$ & $+0.0337$ & $+0.0414$ & $3/3$ & Consistent \\ 
        24 & Severe OOD & $\Delta J$ & $-8.088$ & $-1.499$ & $+10.040$ & $1/3$ & Inconsistent \\ 
        24 & Severe OOD & $\Delta_{\mathrm{RMSE}}$ & $-0.0014$ & $+0.0161$ & $-0.0020$ & $1/3$ & Inconsistent \\ 
    \bottomrule 
    \end{tabular} 
    \end{table*}

    The paired analysis sharpens the aggregate result. Under nominal and in-distribution conditions, the HQ-RZZ return improvement over the exact separable surrogate has the same sign for all three training seeds at both network sizes. The corresponding RMSE direction is also consistent in all reported nominal and ID comparisons. 

    \begin{figure}[h!]
     \subfigure[]{
        \includegraphics[width=0.22\textwidth,height=0.125\textheight]{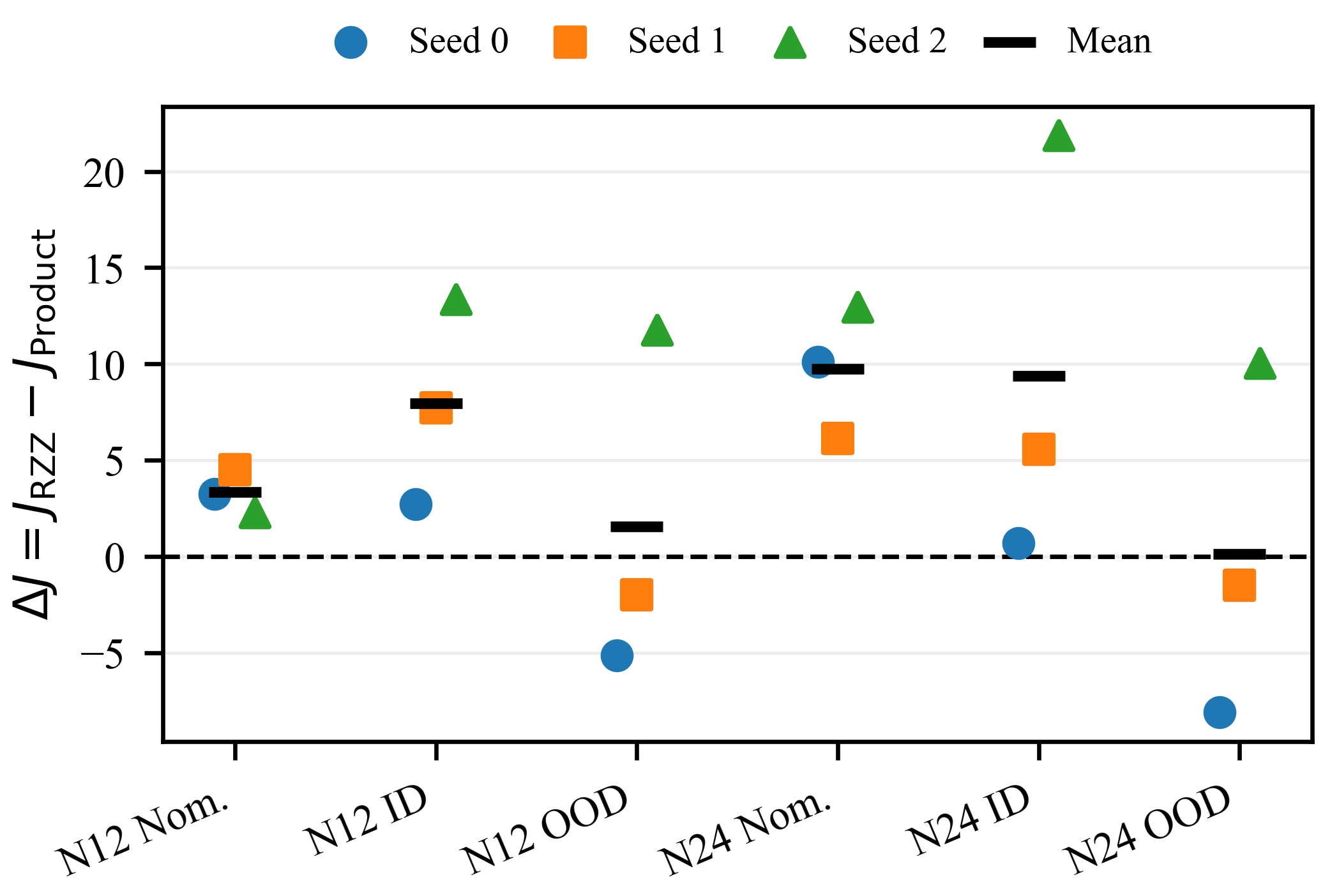}
	    \label{fig:a_BC_warmstart_vs_final_MAPPO} 
        }
	\hspace*{-.05in}
    \subfigure[]{
        \includegraphics[width=0.22\textwidth,height=0.125\textheight]{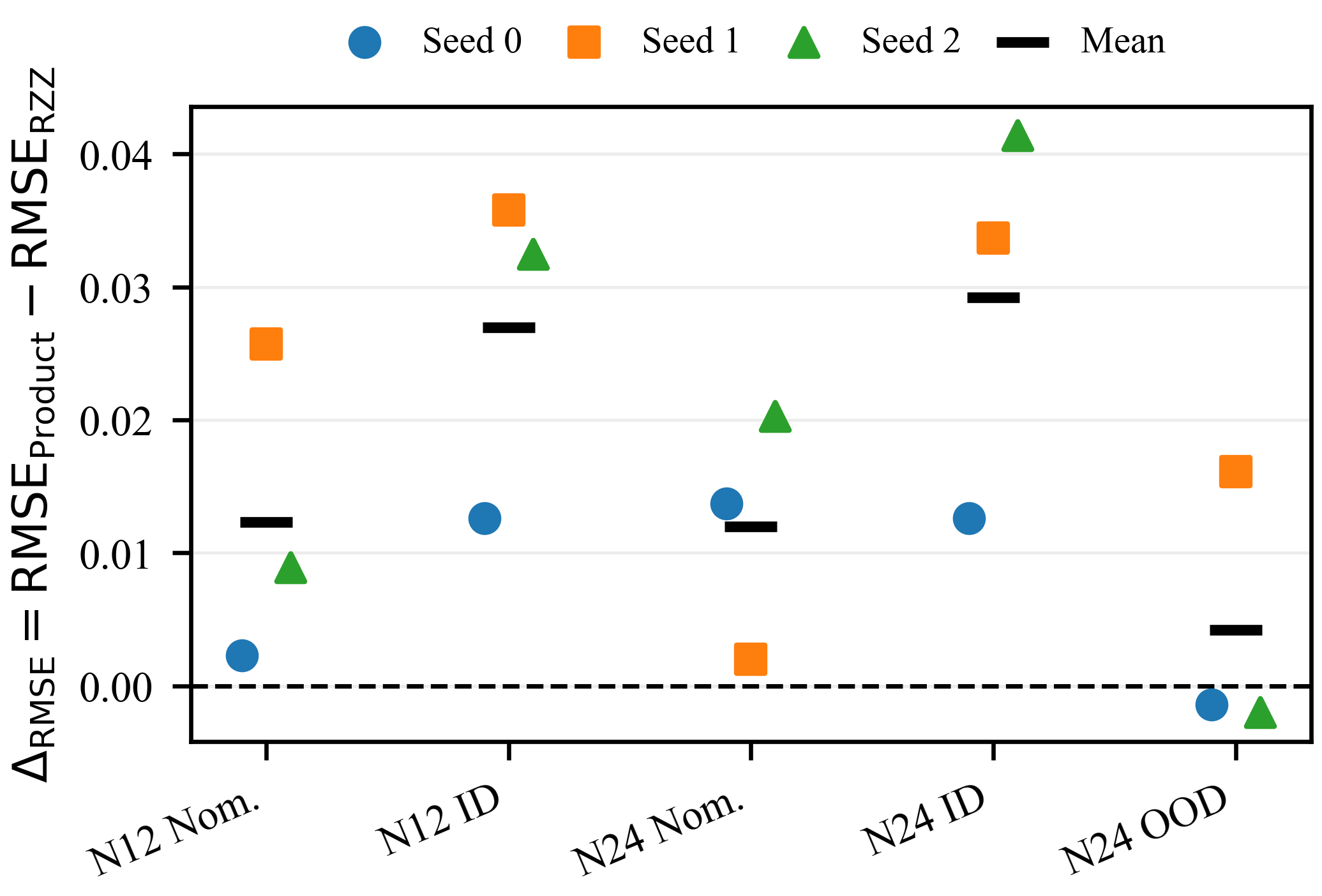}
        \label{fig:b_paired_RMSE_RZZ_vs_product} 
        }
    \vspace{-0.2cm}
	\caption{Controlled representation analysis. (a) Per-training-seed return difference $\Delta J$ and (b) tracking improvement $\Delta_{\mathrm{RMSE}}$. Positive values favor HQ-RZZ. The improvement direction is consistent across all three independent training seeds under nominal and in-distribution conditions at both $N=12$ and $N=24$, whereas the severe-OOD comparison is not seed-consistent. The exact separable forward-map check gives $\max |q_{\mathrm{statevector}}-q_{\mathrm{Bloch}}| =4.768\times10^{-7}$.}
    \label{fig:learning_comm}
    \end{figure}
    
    The exact surrogate also constrains the interpretation of the no-entanglement statevector model. Proposition~\ref{prop:product} shows that $\mathrm{HQ\ No\!-\!Ent.} \equiv \mathrm{Analytic\ Product}$ as noiseless feature maps under matched parameters. Their independently trained returns therefore should not be interpreted as evidence for or against a quantum mechanism.

    A second important observation is that the classical trigonometric control is highly competitive, particularly in tracking RMSE. Together with the active parameter analysis in Section~\ref{subsec:pruning}, this means that the current experiment establishes $\mathrm{RZZ} > \mathrm{exact\ separable}$ in the studied nominal/ID regimes, but does not by itself establish $\mathrm{RZZ} > \mathrm{interaction\mbox{-}matched\ classical}$. That stronger comparison requires the active-ring classical control described by the mechanism hierarchy in Section~\ref{subsec:mechanism_hierarchy}.

\subsection{Contribution of MAPPO Beyond Behavior Cloning}
\label{subsec:bc_results}
    Since behavior cloning initializes the actor from a greedy controller, it is important to determine whether the final policy merely reproduces that heuristic or whether reinforcement learning contributes additional coordination behavior. 
    For HQ-RZZ at $N=24$, MAPPO substantially improves the mean return relative to behavior cloning. The mean return increases from $17.50$ to $23.22$ under the nominal setting, from $-31.19$ to $-21.39$ under ID stress, and from $-50.95$ to $-45.30$ under severe OOD conditions. The RMSE also decreases across all three settings, from $0.290$ to $0.284$, from $0.412$ to $0.384$, and from $0.434$ to $0.417$, respectively.

    The largest improvement occurs under ID stress, where the BC warm start is substantially weaker than the final MAPPO policy. The final nominal policy also exceeds the Greedy controller in both return and RMSE at $N=24$. These comparisons show that HQ-MAPPO is not merely evaluating a copied heuristic through a different policy representation. 
    
    Under severe OOD conditions, MAPPO still improves over the BC-only checkpoint, but the final learned policy remains substantially weaker than Greedy. Thus, the failure under severe shift cannot be attributed solely to the behavior-cloning initialization; it reflects the operating envelope of the learned policy itself. 

    \begin{figure}[h!]
    \subfigure[]{
        \includegraphics[width=0.22\textwidth,height=0.125\textheight]{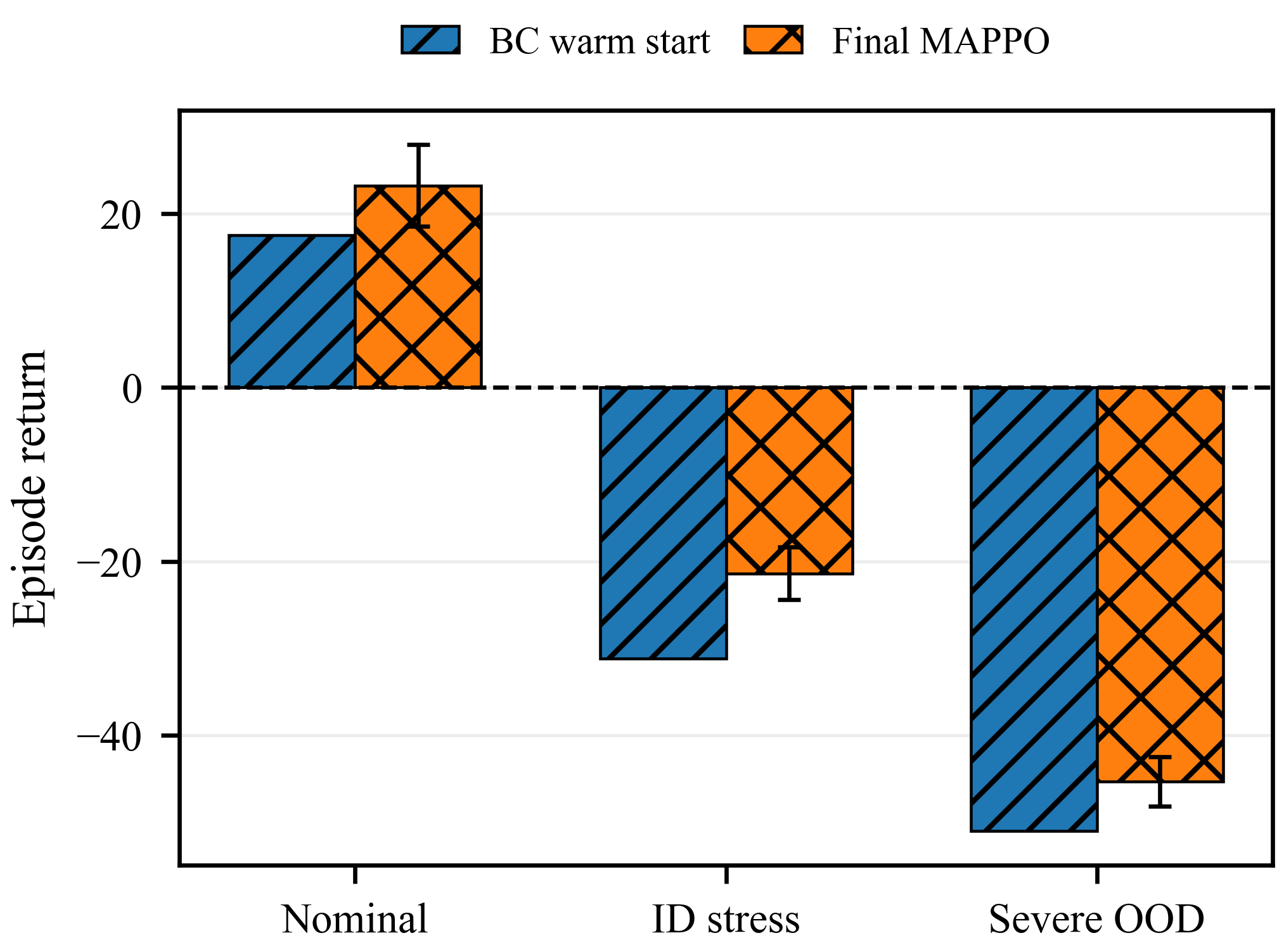}
	    \label{fig:a_BC_warmstart_vs_final_MAPPO} 
        }
	\hspace*{-.05in}
    \subfigure[]{
        \includegraphics[width=0.22\textwidth,height=0.125\textheight]{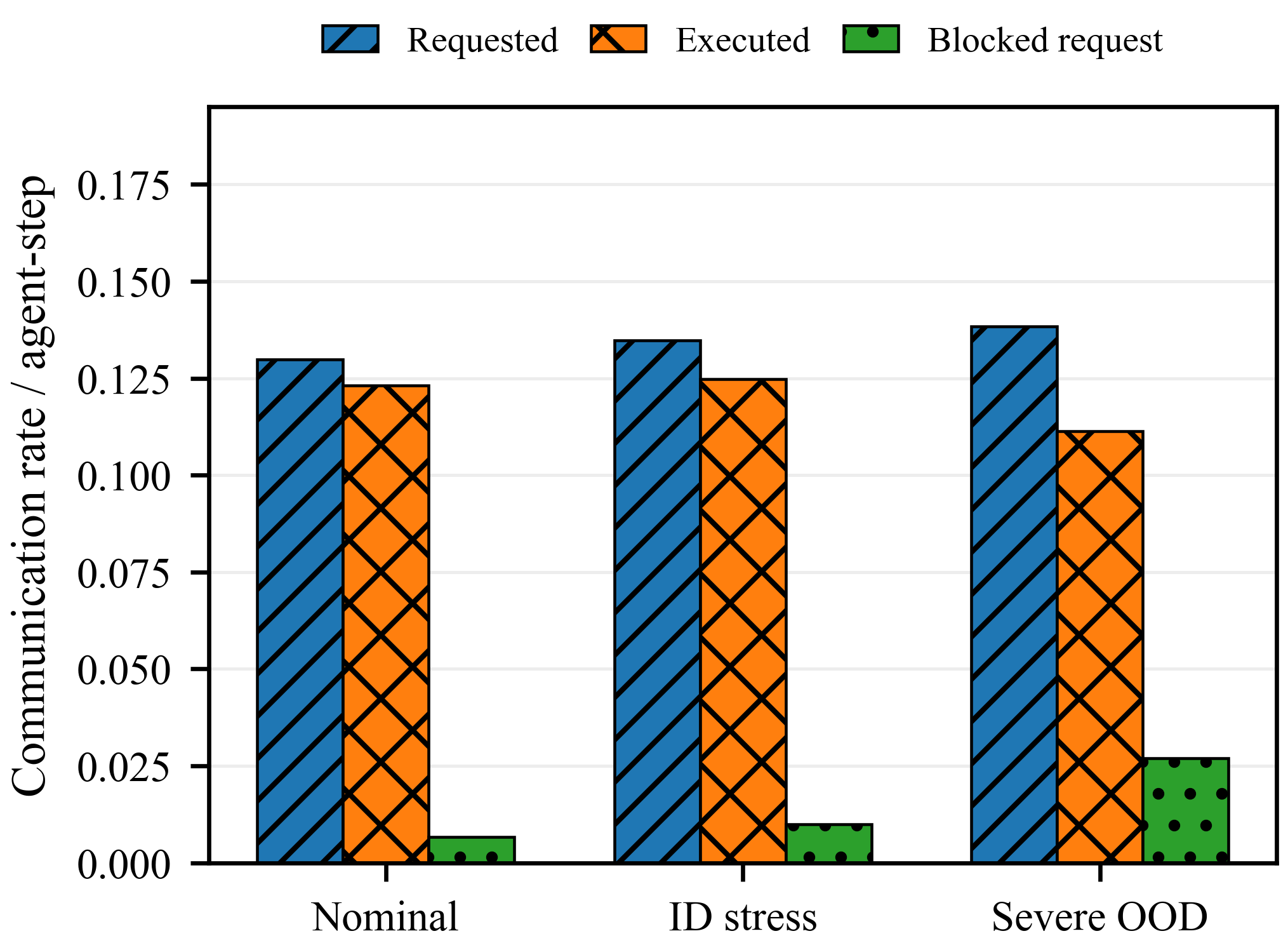}
        \label{fig:b_communication_feasibility} 
        }
    \vspace{-0.2cm}
	\caption{Learning contribution and communication feasibility at $N=24$. (a) Episode return of the HQ-RZZ actor after the behavior-cloning warm start and after constrained MAPPO fine-tuning. MAPPO improves over the BC checkpoint under all three evaluation regimes, with the largest improvement under in-distribution stress. (b) Requested, executed, and blocked communication rates of the final HQ-RZZ policy.}
    \label{fig:learning_comm_comfeas}
    \end{figure}

\subsection{Communication Feasibility and Cyber Reliability}
\label{subsec:communication_reliability_results}
\noindent \textbf{Hard communication feasibility.}
    The token mechanism of Proposition~\ref{prop:hard_budget} guarantees feasibility independently of learning. For $B_C=0.18, T=56$ every sensor can execute at most ten transmissions per episode, giving the hard rate ceiling $\frac{10}{56} \approx 0.1786$. All learned policies remain below this executed-transmission ceiling in the reported evaluation. More importantly, the environment records \emph{requested}, \emph{executed}, and \emph{blocked} communication separately. This distinction reveals whether the actor has learned to account for its finite resource state rather than relying repeatedly on the hard filter.

    For HQ-RZZ at $N=24$, the mean requested rates are approximately $0.130, 0.135, 0.138$ under nominal, ID-stress, and severe-OOD conditions, respectively. The corresponding blocked rates are $0.0067, 0.0099, 0.0270$. The larger OOD blocking rate is consistent with the substantially lower initial energy and more difficult operating conditions. Importantly, link loss does not itself create a blocked transmission: once a transmission is executed, the token and transmission resources have already been spent. Packet loss instead determines whether that executed transmission becomes usable information at a receiver. 
    
    Fig.~\ref{fig:learning_comm}(b) compares requested, executed, and blocked communication for HQ-RZZ at $N=24$. The dashed reference line marks the hard per-agent transmission ceiling $\frac{10}{56}\approx0.1786$.
    Although the actor may request communication when its local token or energy state is insufficient, the execution layer prevents such requests from violating the pathwise communication constraint. The increasing blocked fraction under severe OOD therefore reflects greater pressure on local resources rather than violation of the communication budget.

\noindent \textbf{Delivered information rather than attempted communication.}
    For HQ-RZZ at $N=24$, the mean packet-delivery ratio decreases from approximately $0.984$ under nominal operation to $0.769$ under ID stress and $0.724$ under severe OOD stress. These values affect the sensing task directly because the tracker does not consume attempted transmissions. It operates only on information represented in receiver-side caches after successful graph delivery. The reduction in delivery therefore changes the quality, spatial diversity, and freshness of the measurement pool available to tracking.

\noindent \textbf{True versus perceived tracking quality.}
    The distinction introduced in Section~\ref{subsec:tracker} also reveals a security-relevant calibration issue. For HQ-RZZ at $N=24$, the mean physical and perceived tracking qualities are approximately $0.338$ and $0.501$ under nominal operation, $0.212$ and $0.444$ under ID stress, and $0.178$ and $0.342$ under severe OOD conditions, respectively.

    The ID-stress condition exhibits the largest mean overconfidence gap, approximately $0.444-0.212 = 0.232$. This regime simultaneously includes spoofing, failures, packet loss, and stale information. The result shows why tracker-internal consistency cannot serve as the sole reliability metric: corrupted measurements can remain mutually consistent while yielding inaccurate physical tracks. 
    
    The gap is not monotonic in spoofing probability. Under severe OOD, both true and perceived qualities deteriorate, which reduces the absolute difference even though the corruption rate is higher. Thus, false confidence should be interpreted jointly with physical tracking quality rather than as an independent measure of attack severity. 

    \begin{figure}[h!]
    \subfigure[]{
        \includegraphics[width=0.22\textwidth,height=0.125\textheight]{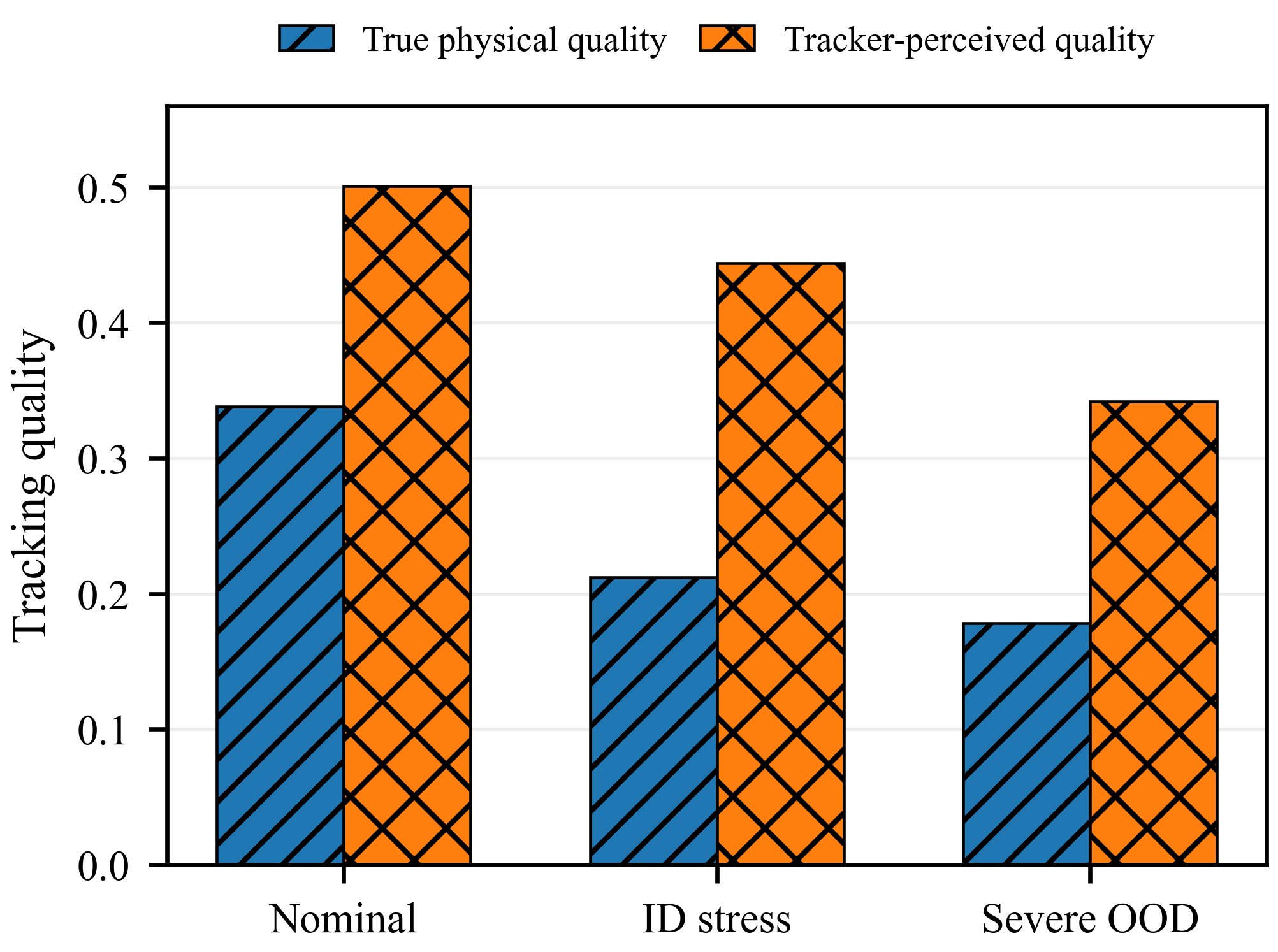}
	    \label{fig:a_true_vs_perceived_tracking_quality} 
        }
	\hspace*{-.05in}
    \subfigure[]{
        \includegraphics[width=0.22\textwidth,height=0.125\textheight]{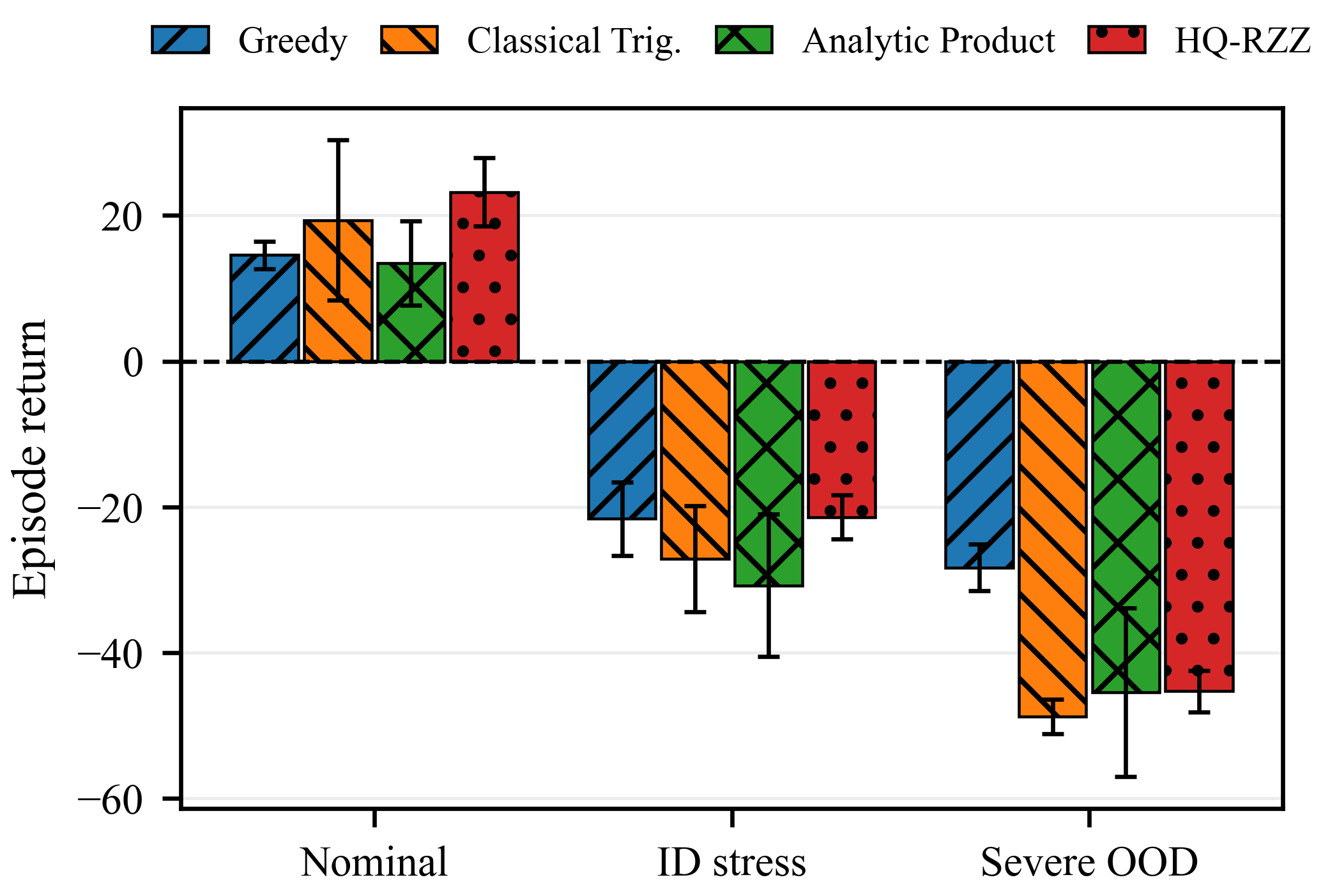}
        \label{fig:b_cyberphysical_robustness_return} 
        }
    \vspace{-0.2cm}
	\caption{Cyber-physical robustness boundary at $N\!=\!24$. (a) True physical tracking quality and tracker-perceived quality for HQ-RZZ under nominal, in-distribution stress, and severe out-of-distribution conditions. The gap between these quantities reveals false confidence induced by stale, incomplete, or corrupted communicated evidence. (b) Episode return across the same regimes for representative learned and heuristic controllers. HQ-RZZ is stronger within the nominal and in-distribution operating envelope, whereas severe OOD stress favors the conservative hand-designed heuristic.}
    \label{fig:robustness_boundary}
    \end{figure}

    Fig.~\ref{fig:robustness_boundary}(a) compares the true physical tracking quality and the tracker-perceived quality of HQ-RZZ at $N=24$. Their separation quantifies false confidence: communicated measurements may be internally consistent enough to support a high perceived score even when the underlying physical source estimates are inaccurate.

\subsection{Computational Cost and Practical Interpretation}
\label{subsec:runtime_results}
    Finally, we compare the classical-software cost of the different actor representations. Table~\ref{tab:runtime} reports the stored actor parameter count, training time, and mean per-actor inference latency measured on the same GPU platform.

    \begin{table*}[h] 
    \caption{Stored actor size and classical-software computational cost. Timing values are mean $\pm$ standard deviation across three training seeds. ``Actor Params.'' reports stored trainable parameters; the functionally active VQC parameter count is analyzed separately in Table~\ref{tab:active_quantum_parameters}.} 
    \label{tab:runtime} 
    \centering 
    \begin{tabular}{lrrrrl} 
    \toprule 
        \textbf{Model} & \textbf{Actor Params.} & \textbf{Critic Params.} & \textbf{Training Time (s)} & \textbf{Latency (ms)} & \textbf{Representation} \\ 
    \midrule 
        Classical MAPPO & 2929 & 29761 & $83.35\pm3.60$ & $0.264\pm0.004$ & MLP \\ 
        Classical Trig. & 2963 & 29761 & $95.43\pm1.02$ & $1.029\pm0.063$ & Periodic classical \\ 
        Analytic Product & 2963 & 29761 & $103.49\pm1.48$ & $1.470\pm0.018$ & Exact separable surrogate \\ 
        HQ No-Ent. & 2963 & 29761 & $409.01\pm11.42$ & $18.551\pm0.137$ & 6Q separable statevector \\ 
        HQ-RZZ & 2975 & 29761 & $452.32\pm6.83$ & $20.291\pm1.181$ & 6Q RZZ statevector \\ 
    \bottomrule 
    \end{tabular} 
    \end{table*}

    Two conclusions follow. First, the simulated quantum actors do not provide a classical-software latency advantage. The analytic product surrogate requires approximately $1.47\ \mathrm{ms}$ per actor evaluation, whereas HQ No-Entanglement requires approximately $ 18.55\ \mathrm{ms}$ and HQ-RZZ requires approximately $20.29\ \mathrm{ms}$. The statevector implementation is similarly several times slower during training. 
    
    Second, stored trainable parameter count is a poor proxy for execution cost. HQ-RZZ contains only slightly more stored parameters than the classical controls, but exact classical statevector propagation scales with the Hilbert-space dimension rather than with parameter count alone. Conversely, Proposition~\ref{prop:prune} shows that the reported HQ-RZZ actor contains a terminal block whose parameters and gates are functionally inactive under the adopted readout. The trained policy therefore admits an exactly equivalent pruned inference realization with a smaller active circuit. 
    
    Taken together, the experimental evidence supports a specific systems-level conclusion. Within the randomized operating envelope, HQ-RZZ provides a repeatable improvement over the exact separable representation and supports zero-shot execution on a larger sensor team while respecting the physical communication constraint. The gain is strongest when tracking quality, energy, and communication are evaluated jointly. At the same time, the classical trigonometric control remains competitive, severe OOD conditions favor hand-designed heuristics, and statevector simulation incurs substantial classical computational overhead. These results define both the utility and the present boundary of the proposed interaction-aware hybrid policy.
\section{Conclusion} 
\label{sec:conclusion}  
    We introduced \emph{HQ-MAPPO}, a communication-aware hybrid quantum--classical MARL framework for resource-constrained multi-source tracking in distributed sensor networks. The method jointly coordinates sensing fidelity and communication under partial observability, finite energy, lossy links, sensor failures, and corrupted measurements, while enforcing a pathwise communication budget and using a permutation-invariant centralized critic during training. Policies trained with $N=12$ sensors execute without architectural modification at $N=24$. In the nominal zero-shot setting, HQ-RZZ achieves $23.22\pm4.68$ return and $0.284\pm0.013$ tracking RMSE while using less energy and communication than Greedy; under severe OOD shift, however, the hand-designed heuristic is more robust. A second contribution is the controlled analysis of the hybrid representation. We proved that the no-entanglement circuit has an exact classical Bloch-vector realization and that the terminal $R_Z$--$R_{ZZ}$ block is redundant for the adopted $Z/ZZ$ readout, leaving six functionally active ring interactions. Across all three training seeds, HQ-RZZ improves over the exact separable surrogate under nominal and in-distribution conditions at both tested network sizes. These results support the usefulness of an interaction-aware representation for adaptive sensing, but do not establish a uniquely quantum advantage because an interaction-matched classical pairwise control remains necessary. Overall, the study shows that effective self-adaptive sensing requires jointly deciding \emph{what to sense}, \emph{what to communicate}, and \emph{when scarce resources justify those actions}. Future work should evaluate the pruned circuit from scratch, introduce active-interaction-matched classical controls, broaden source and topology regimes, and develop OOD-aware adaptation or fallback mechanisms.

\bibliographystyle{IEEEtran}
\bibliography{References.bib}


\end{document}